\documentclass[11pt,a4paper]{article}
\usepackage{authblk}
\usepackage[T1]{fontenc}
\usepackage{lmodern}
\usepackage{amsmath,amssymb,amsthm,mathtools}
\usepackage{enumitem}
\usepackage{framed}
\usepackage{microtype}
\usepackage[margin=25mm]{geometry}
\usepackage[small]{caption}
\usepackage{graphicx}
\usepackage{xcolor}
\definecolor{myblue}{HTML}{0088cc}
\definecolor{myorange}{HTML}{f26924}
\colorlet{paleblue}{myblue!5!white}
\colorlet{paleorange}{myorange!5!white}
\usepackage{tikz}
\usepackage{tcolorbox}
\usepackage[linktocpage=true,colorlinks,allcolors=myblue]{hyperref}
\usepackage{nicefrac}
\ifdefined\newcounteralias\else
  \usepackage{thmtools}
\fi
\usepackage[capitalize]{cleveref}

\DeclareUrlCommand{\path}{}
\newenvironment{tbox}{\begin{tcolorbox}[
    colback=paleorange,
    colframe=orange
    ]}
{\end{tcolorbox}}

\newtheorem{theorem}{Theorem}
\newtheorem{lemma}[theorem]{Lemma}
\newtheorem{corollary}[theorem]{Corollary}
\newtheorem{observation}[theorem]{Observation}
\crefname{observation}{Observation}{Observations}

\newcommand{\WW}{\mathcal{W}}
\newcommand{\half}{\nicefrac{1}{2}}
\newcommand{\view}{\mathcal{V}}

\newcommand{\VV}{\mathcal{V}}

\DeclareMathOperator{\poly}{poly}

\newcommand{\myaff}[1]{\,$\cdot$\, {\small #1}\par\medskip}

\newenvironment{myabstract}
{\list{}{\listparindent 1.5em
        \itemindent    \listparindent
        \leftmargin    0cm
        \rightmargin   0cm
        \parsep        0pt}%
    \item\relax}
{\endlist}

\newenvironment{mycover}
{\list{}{\listparindent 0pt
        \itemindent    \listparindent
        \leftmargin    0cm
        \rightmargin   1.5cm
        \parsep        0pt}%
    \raggedright
    \item\relax}
{\endlist}

\hypersetup{
    pdftitle={A lower bound for distributed vertex coloring},
    pdfauthor={Alkida Balliu, Sebastian Brandt, Francesco d'Amore, Kritika Kashyap, Fabian Kuhn, Yannic Maus, Dennis Olivetti, Gustav Schmid, Jukka Suomela}
}

\begin{document}
\begin{mycover}
{\huge\bfseries A Lower Bound for Distributed \\ Vertex Coloring \par}
\bigskip
\bigskip

\textbf{Alkida Balliu}
\myaff{Gran Sasso Science Institute, Italy}

\textbf{Sebastian Brandt}
\myaff{CISPA Helmholtz Center for Information Security, Germany}

\textbf{Francesco d'Amore}
\myaff{Gran Sasso Science Institute, Italy}

\textbf{Kritika Kashyap}
\myaff{TU Graz, Austria}

\textbf{Fabian Kuhn}
\myaff{University of Freiburg, Germany}

\textbf{Yannic Maus}
\myaff{TU Graz, Austria}

\textbf{Dennis Olivetti}
\myaff{Gran Sasso Science Institute, Italy}

\textbf{Gustav Schmid}
\myaff{University of Freiburg, Germany}

\textbf{Jukka Suomela}
\myaff{Aalto University, Finland}

\bigskip
\end{mycover}

\begin{myabstract}
\noindent\textbf{Abstract.}
    Vertex coloring is one of the most widely studied problems in the theory of distributed graph algorithms. In this work, we give the first nontrivial lower bound for $(\Delta+1)$-coloring since the $\Omega(\log^* n)$-round lower bounds from Linial [FOCS '87, SIAM '92] and Naor [SIAM '91] for coloring $n$-cycles. More precisely, we show that no distributed graph algorithm can color the vertices of $n$-vertex graphs of maximum degree at most $\Delta$ with $O(\Delta)$ colors in $o(\log\Delta/\log\log\Delta)+O(\log^*n)$ rounds. When parameterized purely by the number $n$ of vertices, our results extend to lower bounds of $\Omega(\sqrt{\log n / \log \log n})$ rounds for deterministic algorithms and $\Omega(\sqrt{\log \log n / \log \log \log n})$ rounds for randomized algorithms.
\end{myabstract}

\thispagestyle{empty}
\newpage
\pagenumbering{arabic}

\section{Introduction}

Vertex coloring is one of the most widely studied problems in the theory of distributed algorithms. We have an unknown input graph $G=(V,E)$ that represents a computer network, with $n$ nodes and maximum degree $\Delta$, and the task is to produce a proper coloring of the network with $q$ colors.  Each node in $V$ has a unique identifier and hosts a process that communicates with its neighbors in $G$ over the edges $E$. In each synchronous round, a node can exchange messages of arbitrary size with its neighbors and perform arbitrary local computation. This model is commonly known as the LOCAL model~\cite{linial-1987-distributive-graph-algorithms-global,peleg-2000-distributed-computing-a-locality-sensitive}. How many communication rounds are needed until each node can stop and announce its own color? Equivalently, how far does each node need to see in $G$ to determine its own color? Note that in $R$ rounds, each node can learn exactly its $R$-hop view in $G$.

The standard objective is to color the graph with $q=\Delta+1$ colors, which is exactly the number of colors that can be guaranteed by a sequential greedy algorithm. While in the sequential setting, computing a $(\Delta+1)$-coloring is trivial, determining the complexity of the problem in the distributed setting, where all nodes are acting in parallel, has turned out to be a fascinating and challenging endeavor. However, while there is a plethora of different results and techniques on upper bounds for the distributed $(\Delta+1)$-coloring problem, the only existing lower bound is an $\Omega(\log^* n)$ lower bound, which holds both for deterministic~\cite{linial-1987-distributive-graph-algorithms-global,linial-1992-locality-in-distributed-graph-algorithms} and randomized~\cite{naor-1991-a-lower-bound-on-probabilistic-algorithms-for} algorithms. Closing or at least narrowing the gap between the upper and lower bounds has been repeatedly stated to be a key open question of the area~\cite{kuhn-wattenhofer-2006-on-the-complexity-of-distributed,barenboim-elkin-2013-distributed-graph-coloring,hefetz-kuhn-etal-2016-polynomial-lower-bound-for,balliu-brandt-etal-2021-lower-bounds-for-maximal,balliu-brandt-etal-2022-distributed-delta-coloring,grebik-pikhurko-tserunyan-2022-mini-workshop,maus-tonoyan-2022-linial-for-lists,fuchs-kuhn-2025-distributed-delta-1-coloring-in-graphs,fuchs-kuhn-2026-distributed-delta-1-coloring-in-o-sqrt}.

\subsection{Contributions}
We give the first nontrivial lower bound for the $(\Delta+1)$-coloring problem and in fact the more relaxed $O(\Delta)$-coloring problem since the $\Omega(\log^* n)$ lower bounds from \cite{linial-1992-locality-in-distributed-graph-algorithms,naor-1991-a-lower-bound-on-probabilistic-algorithms-for}. As a function of $\Delta$, we show:
\begin{tbox}
    No distributed algorithm can $O(\Delta)$-color vertices in $o(\log \Delta/\log \log \Delta) + O(\log^* n)$ rounds.
\end{tbox}
\noindent
As a function of $n$, we obtain:
\begin{tbox}
    Any deterministic algorithm that $O(\Delta)$-colors vertices requires $\Omega\Bigl(\sqrt{\frac{\log n}{\log\log n}}\,\Bigr)$ rounds.

    \medskip
    Any randomized algorithm that $O(\Delta)$-colors vertices requires $\Omega\Bigl(\sqrt{\frac{\log \log n}{\log \log \log n}}\,\Bigr)$ rounds.
\end{tbox}
\noindent
Our lower bound holds in the usual LOCAL model \cite{linial-1992-locality-in-distributed-graph-algorithms,peleg-2000-distributed-computing-a-locality-sensitive} of distributed computing, both for deterministic algorithms and for randomized algorithms that are correct w.h.p.  As a corollary, the lower bound also holds in the CONGEST model \cite{peleg-2000-distributed-computing-a-locality-sensitive}. We emphasize that our lower bound holds not only for $(\Delta+1)$-coloring (which is the most commonly studied case) but also for e.g.\ $100\Delta$-coloring. We also remark that $O(\Delta^2)$-coloring is known to be strictly easier: it can be solved in $O(\log^* n)$ rounds independently of $\Delta$ \cite{linial-1992-locality-in-distributed-graph-algorithms,szegedy-vishwanathan-1993-locality-based-graph-coloring}. When expressed as a function of $\Delta$ and $n$, our lower bounds are \[\textstyle\Omega\Big(\min\Big\{\frac{\log \Delta}{\log \log \Delta},\log_\Delta n\Big\}\Big)\] rounds for deterministic algorithms and \[\textstyle\Omega\Big(\min\Big\{\frac{\log \Delta}{\log \log \Delta},\log_\Delta \log n\Big\}\Big)\] rounds for randomized algorithms. The preceding bounds then follow as corollaries. The lower bounds hold on trees and high-girth graphs.

\paragraph{Implications for the massively parallel computation model.}
Assuming the $1$-vs-$2$ cycle conjecture, our LOCAL lower bounds imply that
component-stable low-space MPC algorithms for $(\Delta+1)$-coloring require
$\Omega(\log\log n)$ rounds deterministically and $\Omega(\log\log\log n)$
rounds with randomization~\cite{ghaffari-kuhn-uitto-2019-conditional-hardness-results,czumaj-davies-parter-2021-component-stability-in-low}.
The conditional randomized lower bound is tight~\cite{chang-fischer-etal-2019-the-complexity-of-delta-1,rozhon-ghaffari-2020-polylogarithmic-time-deterministic}.
Czumaj, Davies, and Parter~\cite{czumaj-davies-parter-2021-improved-deterministic-delta}
give a deterministic $O(\log\log\log n)$-round algorithm that is
component-unstable and uses exponential local computation.
Together with our deterministic lower bound, this gives a conditional
separation for $(\Delta+1)$-coloring between component-stable and
component-unstable deterministic low-memory MPC algorithms.

\subsection{Prior work}

Vertex coloring has been at the core of distributed and parallel graph algorithms since the early days of this area in the 1980s. Cole and Vishkin~\cite{cole-vishkin-1986-deterministic-coin-tossing-with} showed that a ring network can be deterministically colored with $3$ colors in $O(\log^* n)$ parallel time, which immediately also leads to a deterministic $O(\log^* n)$-round algorithm in the distributed setting. In a seminal paper, Linial~\cite{linial-1987-distributive-graph-algorithms-global,linial-1992-locality-in-distributed-graph-algorithms} then showed that $\Omega(\log^* n)$ rounds are needed to deterministically color a ring network with $O(1)$ colors in the distributed setting. This lower bound was extended to randomized algorithms by Naor in \cite{naor-1991-a-lower-bound-on-probabilistic-algorithms-for}. Hence, $(\Delta+1)$-coloring in the LOCAL model requires $\Omega(\log^* n)$ rounds, both for deterministic and randomized algorithms.

Linial~\cite{linial-1987-distributive-graph-algorithms-global,linial-1992-locality-in-distributed-graph-algorithms} also showed that in general graphs, a coloring with $O(\Delta^2)$ colors can be deterministically computed in $O(\log^* n)$ rounds. Together with a basic color reduction that eliminates one color per round, this implies that a $(\Delta+1)$-coloring can be computed in $O(\Delta^2+\log^* n)$ rounds, a bound which was also separately proven in \cite{goldberg-plotkin-shannon-1988-parallel-symmetry} with an algorithm based on the ideas of \cite{cole-vishkin-1986-deterministic-coin-tossing-with}. By using a better single-round color reduction method, the bound can be improved to $O(\Delta\cdot \log\Delta + \log^* n)$~\cite{szegedy-vishwanathan-1993-locality-based-graph-coloring,kuhn-wattenhofer-2006-on-the-complexity-of-distributed}.

In independent work, the distributed complexity of $(\Delta+1)$-coloring was also studied solely as a function of the network size $n$. In this context, the important concept of network decomposition was developed in \cite{awerbuch-goldberg-etal-1989-network-decomposition-and}, which gives a $2^{O(\sqrt{\log n\log\log n})}$-round algorithm for computing a network decomposition and by a simple reduction also for $(\Delta+1)$-coloring. This was improved to $2^{O(\sqrt{\log n})}$ rounds in \cite{panconesi-srinivasan-1992-improved-distributed}. In the randomized setting, there are simple algorithms that solve $(\Delta+1)$-coloring in $O(\log n)$ rounds~\cite{luby-1986-a-simple-parallel-algorithm-for-the-maximal,linial-1992-locality-in-distributed-graph-algorithms,johansson-1999-simple-distributed-delta-1-coloring-of}.

Subsequently, distributed $(\Delta+1)$-coloring was studied in two complexity regimes, a) as a function of the maximum degree $\Delta$ and with an optimal $n$-dependency of $O(\log^* n)$ and b) as a function of the number of nodes $n$.

\paragraph{Complexity as a function of \boldmath$\Delta$.}
For $(\Delta+1)$-coloring in the LOCAL model, any randomized algorithm that is correct with high probability and has a round bound of $O(f(\Delta)+\log^* n)$ on all input graphs can be derandomized with the same asymptotic round bound~\cite{chang-kopelowitz-pettie-2019-an-exponential-separation}. The algorithms discussed below are deterministic. In \cite{barenboim-elkin-kuhn-2014-distributed-delta-1-coloring,barenboim-elkin-2009-distributed-delta-1-coloring-in,kuhn-2009-weak-graph-colorings-distributed-algorithms}, Barenboim, Elkin, and Kuhn introduced defective coloring as a tool for distributed algorithms and used it to obtain an $O(\Delta+\log^* n)$-round $(\Delta+1)$-coloring algorithm. The first algorithm with a sublinear-in-$\Delta$ complexity was by Barenboim~\cite{barenboim-2016-deterministic-delta-1-coloring-in}. He showed that a $(\Delta+1)$-coloring can be computed in $O(\Delta^{3/4}\log \Delta+\log^* n)$ rounds and an $O(\Delta)$-coloring can be computed in $O(\sqrt{\Delta}\log^3\Delta +\log^* n)$ rounds. The upper bound for $O(\Delta)$-coloring improves to $O(\sqrt{\Delta}+\log^* n)$ by combining with the techniques of \cite{barenboim-elkin-goldenberg-2018-locally-iterative}. The $(\Delta+1)$-coloring bound was subsequently improved in several steps to $O(\sqrt{\Delta}\log^{5/2}\Delta + \log^* n)$ rounds by Fraigniaud, Heinrich, and Kosowski~\cite{fraigniaud-heinrich-kosowski-2016-local-conflict}, to $O(\sqrt{\Delta\log\Delta} \log^*\Delta + \log^* n)$ rounds by Barenboim, Elkin, and Goldenberg~\cite{barenboim-elkin-goldenberg-2018-locally-iterative}, to  $O(\sqrt{\Delta\log\Delta} + \log^* n)$ rounds by Maus and Tonoyan~\cite{maus-tonoyan-2022-linial-for-lists}, and recently to $O(\sqrt{\Delta}+\log^* n)$ by Fuchs and Kuhn~\cite{fuchs-kuhn-2026-distributed-delta-1-coloring-in-o-sqrt}.

\paragraph{Complexity as a function of \boldmath$n$.}
Progress in this regime was first obtained for randomized algorithms. Schneider and Wattenhofer~\cite{schneider-wattenhofer-2010-a-new-technique-for} and Barenboim, Elkin, Pettie, and Schneider~\cite{barenboim-elkin-etal-2012-the-locality-of-distributed} showed that $(\Delta+1)$-coloring can be computed in $o(\log n)$ rounds, if $\log\Delta=o(\log n)$. In particular, \cite{barenboim-elkin-etal-2012-the-locality-of-distributed} introduced graph shattering to distributed symmetry breaking. The paper first uses an $O(\log\Delta)$-round randomized algorithm to compute a partial coloring that essentially reduces the problem to coloring isolated components of size $\poly\log n$. Then, the small components are resolved by the best deterministic algorithm in time $2^{O(\sqrt{\log\log n})}$. The pre-shattering complexity was subsequently improved from $O(\log\Delta)$ to $O(\sqrt{\log\Delta})$ in \cite{harris-schneider-su-2016-distributed-delta-1-coloring} and to $O(\log^*\Delta)$ by Chang, Li, and Pettie in \cite{chang-li-pettie-2018-an-optimal-distributed-delta-1} (see also \cite{ghaffari-halldorsson-etal-2026-robust-shattering}). From there, the best randomized complexity has been equal to the best deterministic complexity on graphs of size $\poly\log n$. On the deterministic side, a major breakthrough was achieved by Rozho{\v{n}} and Ghaffari in \cite{rozhon-ghaffari-2020-polylogarithmic-time-deterministic}, who gave an $O(\log^7 n)$-round algorithm for computing a network decomposition, which in turn yielded deterministic and randomized $(\Delta+1)$-coloring algorithms running in $O(\log^7 n)$ and $O(\log^7\log n)$ rounds, respectively. The complexity of $(\Delta+1)$-coloring was improved through faster network decomposition~\cite{ghaffari-grunau-rozhon-2021-improved-deterministic,ghaffari-grunau-etal-2023-improved-distributed-network}, local rounding~\cite{ghaffari-kuhn-2021-deterministic-distributed-vertex,faour-ghaffari-etal-2023-local-distributed-rounding}, and algorithms combining the two~\cite{ghaffari-grunau-2023-faster-deterministic-distributed,ghaffari-grunau-2024-near-optimal-deterministic-network}, leading to the current state-of-the-art bounds of $\tilde{O}(\log^{5/3} n)$ rounds for deterministic and $\tilde{O}(\log^{5/3}\log n)$ rounds for randomized algorithms.

\paragraph{Existing work on lower bounds.}
While there is a long line of work on upper bounds for $(\Delta+1)$-coloring, there has been very little progress on lower bounds. For the general $(\Delta+1)$-coloring problem, the only known lower bound is the $\Omega(\log^* n)$ lower bound from \cite{linial-1987-distributive-graph-algorithms-global,linial-1992-locality-in-distributed-graph-algorithms,naor-1991-a-lower-bound-on-probabilistic-algorithms-for}, which holds for deterministic and randomized algorithms for the case $\Delta=2$. In fact, this lower bound even fails to hold as soon as $\Delta$ becomes only mildly super-constant. Apart from the classical $\Omega(\log^* n)$ lower bound, the only other known lower bounds are for restricted families of algorithms~\cite{szegedy-vishwanathan-1993-locality-based-graph-coloring,kuhn-wattenhofer-2006-on-the-complexity-of-distributed,kuhn-2009-local-multicoloring-algorithms-computing-a,hefetz-kuhn-etal-2016-polynomial-lower-bound-for,maus-2023-distributed-graph-coloring-made-easy}. Those works in particular look at algorithms that run in a single round and they exactly capture how much a given coloring can be improved in one round. In addition, \cite{hefetz-kuhn-etal-2016-polynomial-lower-bound-for} shows that in the SET-LOCAL model, which is a very significantly restricted version of the LOCAL model, $(\Delta+1)$-coloring requires $\Omega(\Delta^{1/3})$ rounds.

Note that the lack of lower bounds for $(\Delta+1)$-coloring is in stark contrast to the situation for closely related problems, such as in particular the problems of computing a maximal independent set (MIS) or a maximal matching, for which there is a long line of work on lower bounds~\cite{kuhn-moscibroda-wattenhofer-2016-local-computation,balliu-brandt-etal-2021-lower-bounds-for-maximal,balliu-brandt-etal-2022-distributed-delta-coloring,khoury-schild-2025-round-elimination-via-self-reduction,khoury-schild-2026-no-truly-sublogarithmic-round}.
For both problems, Balliu et al.~\cite{balliu-brandt-etal-2021-lower-bounds-for-maximal} rule out an $o(\Delta)+O(\log^* n)$-round LOCAL algorithm even when randomization is allowed.
As a function of $n$ alone, the best known lower bounds are $\Omega(\log n/\log\log n)$ rounds for deterministic algorithms for either problem~\cite{balliu-brandt-etal-2021-lower-bounds-for-maximal}, $\Omega(\log n/\log\log n)$ rounds for randomized MIS~\cite{khoury-schild-2026-no-truly-sublogarithmic-round}, and $\Omega(\sqrt{\log n})$ rounds for randomized maximal matching~\cite{khoury-schild-2025-round-elimination-via-self-reduction}.
Those bounds tightly or closely match the existing upper bounds.
Both problems admit deterministic $O(\Delta+\log^* n)$-round algorithms~\cite{barenboim-elkin-kuhn-2014-distributed-delta-1-coloring,panconesi-rizzi-2001-some-simple-distributed-algorithms}.
In terms of $n$ alone, the best published upper bounds for both problems are $\tilde{O}(\log^{5/3} n)$ deterministic rounds~\cite{ghaffari-grunau-2024-near-optimal-deterministic-network}\footnote{Corollary~1.3 of Ghaffari and Grunau's publicly posted \href{https://github.com/sigact-stoc/stoc2027/releases/download/papers-2/1024.pdf}{STOC 2027 submission \#1024} claims a deterministic $\tilde{O}(\log^{8/5} n)$-round LOCAL algorithm for maximal matching.} and $O(\log n)$ randomized rounds with high probability~\cite{luby-1986-a-simple-parallel-algorithm-for-the-maximal,alon-babai-itai-1986-a-fast-and-simple-randomized,israeli-itai-1986-a-fast-and-simple-randomized-parallel}.

\subsection{A high-level tour of the proof} 
On a high level, we will define a family of problems that we call \emph{witness coloring} in which nodes output a separate \emph{set of colors} for each incident neighbor. Informally, these problems satisfy that, if a variant of witness coloring can be solved in $k$ rounds, then it is possible to solve a slightly more relaxed variant of witness coloring in $k-1$ rounds, \emph{on most of the nodes}.
By repeating this argument, we obtain an algorithm that runs in $0$ rounds and solves some variant of witness coloring on many nodes. If we start from $k \in o(\log \Delta / \log \log \Delta)$, we are able to prove that the obtained $0$-round algorithm solves a problem that cannot actually be solved in $0$ rounds, reaching a contradiction.

While the core idea is really that simple, in order to prove it we need to add a few technical details. In fact, the proof is structured as follows:
\begin{itemize}
    \item We define $\WW(d_i,r_i)$, that is, the witness problem with suitable parameters $d_i$ and $r_i$.
    \item We show that a standard deterministic $O(\Delta)$-coloring algorithm $A$ running in $k$ rounds is able to solve $\WW(d_k,r_k)$ without ever failing.
    \item Forward pass: We recursively define faster algorithms for witness coloring. Inductively, for $1\leq i\leq k$, given an $i$-round algorithm $A_i$ for $\WW(d_i,r_i)$, we define an $(i-1)$-round algorithm $A_{i-1}$ for $\WW(d_{i-1},r_{i-1})$. Importantly, at this point, we will not claim anything about the correctness of the defined algorithms.
    \item We show that, for a suitable choice of parameters $d_0$ and $r_0$, $A_0$ must fail on many nodes.
    \item Backward pass: We then proceed backwards, showing that, assuming $A_i$ fails often, we can construct instances where $A_{i+1}$ also fails often.
    \item We obtain that $A_k$ fails at least once, which is a contradiction.
\end{itemize}

\paragraph{Comparison with standard round elimination.}
While the proof is inspired by the round elimination technique,\footnote{Round elimination constructs a sequence of problems $P_k,P_{k-1},\ldots,P_0$ in which an $i$-round algorithm for $P_i$ yields an $(i-1)$-round algorithm for $P_{i-1}$. If $P_0$ is impossible in zero rounds, then a $k$-round algorithm for $P_k$ would give a contradiction.} it requires several new ideas. Typical round elimination proofs start by proving that, in a simpler setting with no randomness and no IDs, if a problem $P_i$ can be solved in $i$ rounds, then the next problem of the sequence, $P_{i-1}$, can be solved in $i-1$ rounds \emph{on all nodes} with some algorithm $A_{i-1}$.
Then, known \emph{black-box techniques} \emph{lift} the obtained lower bound to the standard LOCAL model.  Such arguments rely on considering the same setting, but where nodes are also allowed to use randomness, and then upper bound how the failure probability evolves for the algorithms in the sequence. We use the forward and backward passes described above because the usual black-box lifting arguments do not apply in our setting, where $A_{i-1}$
may \emph{fail on some nodes}. We could not find a way to adapt these arguments to this new way of applying the round elimination technique, and we leave finding a direct proof that avoids the explained detour as an open question. 
In the following, we explain the structure of the proof in more detail.

\paragraph{Witness coloring.} 
The witness coloring problem $\WW(d,r)$ requires nodes to output sets of colors. More precisely, each node needs to output a set of colors on each incident half-edge, subject to some constraints. That is, we split each edge $e = \{u,v\}$ into one half $e_v$ closer to $v$ and one half $e_u$ closer to $u$. All witness coloring problems share the same  \emph{edge constraints}:
\begin{itemize}
	\item For each edge $e=\{u,v\}$, the output sets on its two half-edges must be disjoint.
\end{itemize}

The edge constraint compares the output sets at the two ends of an edge.
A solution must also satisfy a condition at each node. Informally, this
\emph{node constraint} requires sufficiently many of the output sets on
the node's incident half-edges to contain a common nonempty set of colors.
We call such a set a \emph{witness}. We defer the precise definition to
\Cref{sec:witnessColoring} and give an informal intuition below.

In order to prove our lower bound, we will consider a setting in which graphs are $\Delta$-edge-input-colored (which makes our lower bounds stronger), and the requirements of $\WW(d,r)$ on the nodes will depend on the colors of the edges.
 In this setting, the two
parameters of $\WW(d,r)$ play the following roles.
\begin{itemize}
	\item The parameter $d$ determines which output sets matter for the node constraint.
	At each node, we look only at the half-edges with input colors
	$1,\ldots,d$.
\item The parameter $r$ bounds the size of the witness. Increasing $r$ relaxes the node constraint by allowing larger witnesses,
which then need to be contained in fewer of the $d$ output sets.  When $r=1$, the witness is a
single color that must appear in all $d$ output sets, so witness coloring
is equivalent to ordinary vertex coloring on the subgraph formed by the
selected edges.
\end{itemize}

\paragraph{Forward pass.}
We will argue that any $k$-round algorithm $A$ for coloring can be trivially converted into a $k$-round algorithm $A_k$ for $\WW(\Delta,1)$.
Then, for each $i$, we will recursively define an $(i-1)$-round algorithm $A_{i-1}$ as a function of $A_i$. Algorithm $A_i$ is meant to be an algorithm for $\WW(d_i,r_i)$, but at this step we will not claim anything about the correctness of $A_i$. What will intuitively hold is that, if $A_i$ is correct, then $A_{i-1}$ is correct on many nodes, and the rest of the proof will formally prove this intuition. The definition of $A_{i-1}$ relies on a standard \emph{simulation argument}: $A_{i-1}$ sees a bit less of the input graph compared to $A_i$, and it can ask what $A_i$ would output on each possible way the view of $A_{i-1}$ could continue. For each way the graph could continue, $A_{i-1}$ gets one output, and as a function of the obtained outputs it tries to solve $\WW(d_{i-1},r_{i-1})$. The parameter $d_i$ decreases the smaller $i$ gets and $r_i$ increases the smaller $i$ becomes. The witness problem $\WW(d,r)$ gets easier the smaller $d$ and the larger $r$ gets and we require $\WW(d_0,r_0)$ to be a nontrivial problem. Hence, the evolution of these parameters poses the limit of the proof at a roughly logarithmic number of rounds as a function of $\Delta$.

\paragraph{The ID graph.}
For technical reasons, we need to \emph{limit} the possible views that $A_{i-1}$ needs to consider when simulating $A_i$, to guarantee a property called \emph{independence} \cite{brandt-2019-an-automatic-speedup-theorem-for}. This is a \emph{standard issue} that all results that use the round elimination technique need to handle. There are two known ways to handle this issue, one is using randomization \cite{brandt-fischer-etal-2016-a-lower-bound-for-the,balliu-brandt-etal-2022-distributed-delta-coloring}, and the other is restricting the possible ID assignments \cite{balliu-boudier-etal-2024-tight-lower-bounds-in-the,brandt-chang-etal-2022-local-problems-on-trees-from-the}. For the specific setting of our work, it turns out that restricting the ID assignments gives an easier proof. 
In more detail, we fix a graph $H$ (where nodes are assigned IDs) called ID graph, and any execution of an algorithm that we will consider will be on a subgraph of $H$. In fact, we define all algorithms $A_i$ for $0\leq i<k$ only for views appearing in $H$. 
The nodes of $H$ are numbers from $1$ to $N$, for some $N$ to be fixed later. When constructing an instance for an algorithm, if we put nodes with IDs $x$ and $y$ as neighbors, it is required that $\{x,y\}$ is an edge of $H$. Moreover, $H$ has high girth to ensure that the instances that we consider are always trees. Importantly, $H$ will have degree significantly larger than $\Delta$, to ensure that we have many ways to pick instances from $H$, so that we keep the problem nontrivial. 

\paragraph{\boldmath $A_0$ is bad.} 
While defining each algorithm $A_i$, we will preserve the following invariant: if $A_i$ does not violate the edge constraint (that is, producing disjoint sets over all edges), then $A_{i-1}$ also does not violate the edge constraint.
Hence, if we assume that $A$ is correct, then $A_k$ satisfies this requirement, and by induction $A_0$ satisfies this requirement as well.
However, since $A_0$ is a $0$-round algorithm, it sees only the ID of the node on which it is executed, which heavily restricts the possible strategies that $A_0$ could use.
We argue that not violating the \emph{edge constraint} implies that $A_0$ fails the \emph{node constraint} of $\WW(d_0,r_0)$ on many nodes, even if $r_0$ is large.

\paragraph{All algorithms are bad.} 
At this point, we know $A_0$ must fail often.
We inductively prove that, if $A_i$ fails often, then also $A_{i+1}$ fails often. To do this, we maintain a set of \emph{views} $\VV_i$ of radius $i$, one view for each node of $H$. Each view is a pair $(v,G_v)$, where $v$ is a node of $G_v$ called \emph{center}, and $G_v$ is a subgraph of the ID graph $H$. Intuitively, views describe what an algorithm could potentially see in a real execution: $A_i$ could see $G_v$ when running on $v$. Observe that using a set of views is different from creating a single instance for all nodes: views may not necessarily agree on which parts of $H$ each node sees. However, we will maintain an agreement invariant that allows us to merge \emph{some views} to construct views of larger radius.
For the base case, each view in $\VV_0$ just contains the ID of the node. At each step, we will extend each view: sometimes we will extend views by merging existing views, some other times we will extend views by picking suitable extensions that are valid w.r.t.\ $H$.
We will prove that, if $A_i$ fails on many views of $\VV_i$, then $A_{i+1}$ fails on slightly fewer, but still many views of $\VV_{i+1}$. This will be the core of the proof.

By picking the parameters $d_i$ and $r_i$ in a suitable way, we obtain that $A_k$ fails, which is a contradiction. We will show that we can pick parameters such that the contradiction is reached for any $k \in o(\log \Delta / \log \log \Delta)$.

\section{Problems and algorithms}
\label{sec:witnessColoring}
Throughout this work, we will fix a maximum degree bound $\Delta$ and the number of colors $q = O(\Delta)$.

\paragraph{Coloring.}

We start with the definition of the familiar vertex coloring problem: in the \emph{$q$-coloring problem}, the task is to label the vertices of the input graph with colors from $[q] = \{1,\dotsc,q\}$ such that adjacent nodes have different labels.

We will assume that $A$ is a deterministic LOCAL-model algorithm that finds a $q$-coloring in any $n$-node graph of maximum degree at most $\Delta$ in $k$ rounds; our goal is to show that $k$ cannot be too small. We will later show that our lower bounds hold for randomized algorithms as well. For convenience, we will assume that $\Delta$ is a multiple\footnote{Note that we can round down $\Delta$ if it is not a multiple of $2k$; an algorithm that $q$-colors graphs of maximum degree at most $\Delta$ will of course also work in graphs of maximum degree at most $2k \lfloor \Delta/(2k)\rfloor$.} of $2k$ and that IDs are at most $n^3$. 

\paragraph{Witness coloring.}
We define a family of \emph{witness coloring problems} $\WW(d,r)$ that are parameterized by $d$ and $r$; we will have $\Delta/2 \le d \le \Delta$. Fix a positive integer $q$, and let $[q]=\{1,\ldots,q\}$ be the palette 
of output colors. We use the same palette for all $d$ and $r$, so we
suppress $q$ in the notation $\WW(d,r)$. Problem $\WW(d,r)$ is defined in $d$-regular graphs. An algorithm assigns outputs to half-edges, that is, each edge $e=\{u,v\}$ is split into one half $e_v$ closer to $v$ and one half $e_u$ closer to $u$. The task is to label each half-edge with a subset $L \subseteq [q]$ such that the following conditions hold:
\begin{itemize}
    \item \emph{Edge constraint:} for each edge the two half-edges are labeled with disjoint subsets.
    \item \emph{Node constraint:} for each node there exists a nonempty \emph{witness} $W \subseteq [q]$ with $1 \le |W| \le r$ such that at least $d+1-|W|$ incident half-edges are labeled with a superset of $W$.
\end{itemize}

\begin{figure}[ht]
    \centering
    \includegraphics[page=1]{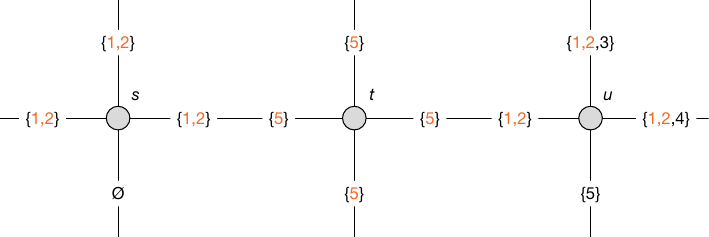}
    \caption{A valid solution to witness coloring $\WW(d,r) = \WW(4,2)$ for $q = 5$. The graph is $4$-regular. All half-edges are labeled with subsets of our color space $\{1,\dotsc,5\}$, and each edge is labeled by two disjoint sets. Node $s$ has a witness $W = \{1,2\}$: it has $d+1-|W| = 3$ incident ports labeled with a superset of $W$. Node $t$ has a witness $W = \{5\}$: it has $d+1-|W| = 4$ incident ports labeled with a superset of $W$. Node $u$ has a witness $W = \{1,2\}$. The witnesses are highlighted in orange.}\label{fig:witness}
\end{figure}

In other words, the node constraint allows at most $|W|-1$ incident half-edges to be labeled with sets that are not supersets of $W$.
See \cref{fig:witness} for an illustration. 
\begin{observation}
	\label{obs:towardsWitnessColoring}
	Any coloring algorithm $A$ can be turned into an algorithm that solves the witness coloring problem $\WW(\Delta,1)$.
\end{observation}
\begin{proof}
If $A$ labels a node with color $c$, then we can use $W = \{c\}$ as the witness and label all incident half-edges with $W$.	
\end{proof} 

\section{Graphs}

We will prove a somewhat stronger lower bound, by constructing a $\Delta$-edge-colored tree of maximum degree $\Delta$ on which the algorithm fails.

To this end, we define an ID graph $H$; this finite graph supplies possible ID assignments. In particular, the nodes of $H$ represent
identifiers, and its edges represent possible adjacencies
between identifiers in the input tree. 
What we aim at showing is, informally, this: if $k$ is too small,
we can find a properly edge-colored subtree of $H$ that represents
a local neighborhood of a $\Delta$-regular tree with edge colors
from $[\Delta]$, on which $A$ fails to produce a proper $q$-coloring.

\paragraph{ID graph.}

We now define an \emph{ID graph $H$} that defines what kind of identifier assignments our algorithm $A$ might see. By assumption, $A$ works for any assignment of unique identifiers, so it certainly has to work for the assignments that follow the structure of $H$. Our ID graph technique is an adaptation of \cite{brandt-chang-etal-2022-local-problems-on-trees-from-the,balliu-boudier-etal-2024-tight-lower-bounds-in-the}.

\begin{figure}
    \centering
    \includegraphics[page=3]{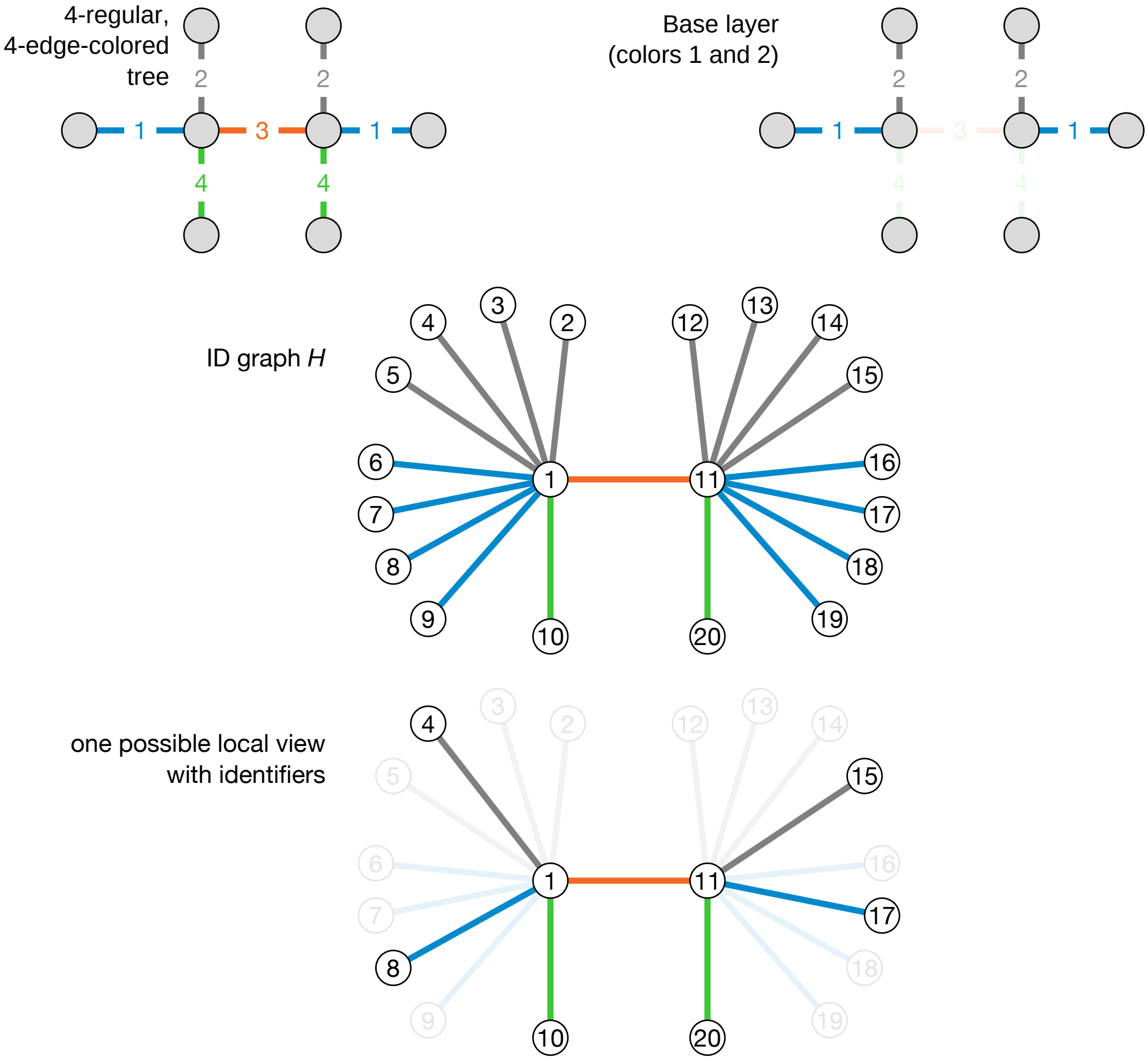}
    \caption{In the $\Delta$-edge-colored $\Delta$-regular
tree, the first half of the color classes forms the base
layer $C_0$. The ID graph $H$ supplies possible identifier
assignments. The ID graph has degree much larger than
$\Delta$: for each base layer color there are many possible
neighbors, while for all other colors there is a unique
neighbor. Note that $H$ is a finite regular graph
(and hence not a tree), but every radius-$(k+1)$ neighborhood
is a tree. (The illustration is schematic; for $\Delta=4$,
the degree of each node of $H$ is in reality
$4^3+4^3+1+1=130$.)}
\label{fig:id-graph}
\end{figure}

We will write $N$ for the number of identifiers, chosen in \Cref{lem:id-graph} as a function of $\Delta$ and $k$. The set of nodes in graph $H$ is $[N] = \{1,\dotsc,N\}$ and each vertex $x\in[N]$ has ID $x$. Each node has degree $\Delta^4/2 + \Delta/2$ and $H$ has girth at least $2k+4$. The edges are labeled with colors $1,\dots,\Delta$ so that each node $v$ has $\Delta^3$ incident edges of each color of the first half of the colors and it has $1$ incident edge of each of the second half of the colors. See \cref{fig:id-graph} for an illustration.

Let us first build some intuition on how we are going to use $H$ to construct local neighborhoods of properly $\Delta$-edge-colored $\Delta$-regular trees.
In order to construct a radius-$k$ neighborhood, we can start by choosing any node $v$ of $H$ as the center of the neighborhood and select one incident edge of each color $c \in [\Delta]$.
For each newly reached node $u$, we recursively select one incident edge of each color except the color of the edge through which we reached $u$.
We repeat this process until we obtain a radius-$k$ neighborhood. 
Since $H$ has no cycles of length less than $2k+4$, the resulting subgraph is a tree, and all its nodes have distinct identifiers from $H$.
Hence, it represents a possible local neighborhood of a properly $\Delta$-edge-colored $\Delta$-regular tree.
Note that we have choice here: for the first half of the colors, there are many different ways to assign identifiers; multiple incident edges of the same color in $H$ represent the freedom of choosing different ID assignments. 
The choices in the first half make the problem difficult enough, so we do not need more choices on the second half.

We care that $N$ is not too large as a function of $\Delta$, that $H$ still has high girth and that some subgraphs of $H$ have small independence number.
We will now formally state the properties of $H$, but defer the proof of the existence of such a graph to the appendix. The existence follows from known randomized graph constructions, but we nevertheless give a fully self-contained proof in \Cref{sec:id-graph}.

\begin{lemma}\label{lem:id-graph}
    For integers $k\ge1$ and $\Delta$ divisible by $2k$ with $\Delta/(2k)\ge2$, there exists a $(\Delta^4/2 + \Delta/2)$-regular simple graph $H$ of $N = 2\Delta^{32k}$ nodes with each edge assigned a color from $[\Delta]$ such that:
    \begin{itemize}
        \item Each vertex $x\in[N]$ has ID $x$.
        \item For each $c \in [\Delta/2]$, each node has exactly $\Delta^3$ incident edges of color $c$.
        \item For each $c \in [\Delta]\setminus[\Delta/2]$, each node has exactly $1$ incident edge of color $c$.
        \item The girth of $H$ is at least $2k+4$.
        \item For each $c \in [\Delta/2]$, the subgraph induced by edges of color $c$ has independence number at most $8N\ln (\Delta^3) / \Delta^3$.
        \item Let $h = \Delta/(2k)$. For each $1 \le i \le k$, the subgraph induced by edges of colors in $\{\Delta/2 + (i-1)h + 1, \ldots, \Delta/2 + ih\}$ has independence number at most $8N\ln (h) / h$.
    \end{itemize} 
\end{lemma}

\section{Forward pass}\label{sec:forward}

Throughout we assume nodes know a fixed ID graph $H$ (note that this makes the lower bound stronger, as it holds \emph{even if} $H$ is globally known). 
We partition the edge colors $C=[\Delta]$ into $k+1$ consecutive intervals and call them layers.
Let $h=\Delta/(2k)$ and $d_i=\Delta/2+ih$ for $0\le i\le k$.
The base layer is the set $C_0=[d_0]$, and the remaining $k$ layers
are $C_i=\{d_{i-1}+1,\ldots,d_i\}$ for $1\le i\le k$.
We write $C_{\le i}=\bigcup_{j\le i} C_j=[d_i]$ and
define $C_{<i}$, $C_{>i}$, and $C_{\ge i}$ analogously. See \cref{fig:tree} for an illustration.

\begin{figure}[h]
    \centering
    \renewcommand{\arraystretch}{1.3}
    \begin{tabular}{r|cccccccccc|cc|cc|cc|cc|cc|}
        \hline
        color & 1 & 2 & 3 & 4 & 5 & 6 & 7 & 8 & 9 & 10 & 11 & 12 & 13 & 14 & 15 & 16 & 17 & 18 & 19 & 20 \\
        \hline
        layer
            & \multicolumn{10}{c|}{$C_0$}
            & \multicolumn{2}{c|}{$C_1$}
            & \multicolumn{2}{c|}{$C_2$}
            & \multicolumn{2}{c|}{$C_3$}
            & \multicolumn{2}{c|}{$C_4$}
            & \multicolumn{2}{c|}{$C_5$} \\
        \hline
            & \multicolumn{16}{c|}{$C_{\le3}$}
            & \multicolumn{4}{c|}{$C_{\ge4}$} \\
            & \multicolumn{16}{c|}{$C_{<4}$}
            & \multicolumn{4}{c|}{$C_{>3}$} \\
        \hline
        $\Delta$  & \multicolumn{20}{c|}{$20$} \\
        \hline
    \end{tabular}
    \caption{The partition of the input edge colors $[\Delta]$
into layers, for $\Delta=20$ and $k=5$.}
    \label{fig:tree}
\end{figure}

Let $r_k=1$, let $b=\lfloor(\ln\Delta)^4\rfloor$,
and define $r_i=b\,r_{i+1}$.
For contradiction, we start with the $k$-round algorithm $A_k$ for the witness coloring problem $\WW(\Delta,1)$  (see \Cref{obs:towardsWitnessColoring}). 
Then we recursively define algorithms
$A_{k-1}, A_{k-2}, \ldots, A_0$, where $A_i$ has runtime $i$
and is meant to solve problem $\WW(d_i,r_i)$ on
$d_i$-regular trees with a proper edge coloring from
$C_{\le i}$ and identifiers assigned according to $H$. Note that $A_i$ has access to the full radius-$i$ views that include edges with colors in $C_{>i}$.
When defining these algorithms, we will not claim anything about their correctness (in fact, they may produce invalid outputs on some input graphs).
The algorithm $A_k$ is obtained from algorithm $A$ via \Cref{obs:towardsWitnessColoring}. 
For $0\le i < k$, each algorithm $A_i$ is defined as a function of $A_{i+1}$. However, we define an intermediate algorithm running on \emph{edges}, $A_{i+\half}$ (which is meant to be an algorithm for $\WW(d_{i+1},r_{i+1})$ on $d_{i+1}$-regular trees where the edge colors come from $C_{\le i+1}$ and the IDs come from $H$). We now define these notions more formally.

Note that $A$ is meant to be an algorithm to be executed on a graph of size $n$, and $A$ may take $n$ as input (i.e., $A$ can be non-uniform, and our lower bounds apply in this setting as well). In the following, we consider an arbitrary $n$ satisfying $n \ge N$, and all the algorithms $A_i$ that we define, and $A$ itself implicitly depend on $n$.

\paragraph{Views.}
Let $\mathcal{N}_i[v]$ denote the radius-$i$ neighborhood
of $v$ in $H$, that is, the set of nodes at distance at
most $i$ from $v$ in $H$ including the node $v$.
A \emph{radius-$i$ view $\view_i(v)$} of a node $v$ is
a pair $(v,G_v)$, where $G_v$ is a properly $\Delta$-edge-colored subtree
of $H$ rooted at $v$ with the topology of a radius-$i$
neighborhood in a $\Delta$-regular tree. In particular, a radius-zero view $\view_0(v)$ at $v$ consists of
its ID and its $\Delta$ ports labeled $1,\ldots,\Delta$.
Note that, by definition, the radius-$i$ views include all input edge colors in $[\Delta]$, even though the
node constraint of $\WW(d_i,r_i)$ is evaluated only on the half-edges with colors in $C_{\le i}$.

Let $e=\{u,v\}$ be an edge of $H$.
A \emph{radius-$(i+\half)$ view $\view_{i+\half}(e)$}
of edge $e$ is a pair $(e,G_e)$, where $G_e$ is a properly
$\Delta$-edge-colored subtree of $H$ containing $e$,
with the topology of an $(i+\half)$-neighborhood of an edge in a
$\Delta$-regular tree containing all nodes at distance
at most $i$ from either endpoint of the edge. That is, $G_e$ is the union of two radius-$i$ node views $\view_i(u)=(u,G_u)$ and $\view_i(v)=(v,G_v)$ such that both $G_u$ and $G_v$ contain $e$.
We say that $e$ is the \emph{center} of the view
$\view_{i+\half}(e)$. In particular, for $i=0$, the view $\view_{\half}(e)$ consists of the IDs and the incident ports of its endpoints.

In all cases considered in the paper, views will be \emph{trees}.

\paragraph{Algorithms.}
An $i$-round node algorithm is a function that maps each view $\view_i(v)$ into an output for each half-edge incident to $v$.
An $(i+\half)$-round edge algorithm is a function that maps each view $\view_{i+\half}(e)$ into an output for the two half-edges that are part of $e$.

\paragraph{Compatible views and extensions.}
Let $e=\{u,v\}$ be an edge of $H$.
For $i\geq 1$, we say that two radius-$i$ views
$\view_i(v)=(v,G_v)$ and $\view_i(u)=(u,G_u)$
\emph{agree} if $(e,G_v\cap G_u)$ is a radius-$(i-\half)$
view of $e$.
For $i=0$, we say that the views agree if $\{u,v\}$
is an edge of $H$.

With an abuse of notation, given an edge $e=\{u,v\}$, we define unions and intersections of node views that agree, in the natural way.
 That is,  $\view_{i+\half}(e)= \view_i(v) \cup \view_i(u) = \view_{i+1}(v) \cap \view_{i+1}(u)$. 
Note that for $i=0$, we explicitly include the central edge $e$ in the union.

A \emph{valid extension} of $\view_i(v)$ at a port $p$
is a radius-$(i+\half)$ view centered at some $p$-colored
edge $e=\{v,u\}$ of $H$, whose radius-$i$ restriction
around $v$ equals $\view_i(v)$.
Similarly, a valid extension of $\view_{i+\half}(e)$
towards $v$ is a radius-$(i+1)$ view centered at $v$,
whose radius-$(i+\half)$ restriction around $e$
equals $\view_{i+\half}(e)$.

We continue with defining the algorithms $A_i$ and
$A_{i+\half}$ for $i=k-1,\ldots,0$.
Note that the algorithms are only defined for views
that appear in the fixed ID graph $H$. For any two nodes $u,v$ in $H$ and an edge $e=\{u,v\}$
of color $p$, let $A_i(\view_i(v),v,p)$ and
$A_{i+\half}(\view_{i+\half}(e),v,p)$ denote the outputs
of $A_i$ and $A_{i+\half}$, respectively, on port $p$ at $v$
(i.e., on the half-edge $e_v$).

\paragraph{\boldmath Defining $A_{i+\half}$ as a function of $A_{i+1}$.}

We define $A_{i+\half}$ as a function of $A_{i+1}$.
For this purpose, let $e=\{u,v\}$ be an edge of color $p$
and fix a view $\view_{i+\half}(e)$.
Let $X_v$ be the set of valid extensions of
$\view_{i+\half}(e)$ towards $v$.
Evaluate $A_{i+1}$ on each element of $X_v$, take the set
obtained on the half-edge $(v,e)$ and let $S_v$ be the union
of the resulting sets. Output $S_v$ on the port $p$ of $v$.
That is, $ A_{i+\half}(\view_{i+\half}(e),v,p) = \bigcup_{\view_{i+1}(v)\in X_v} A_{i+1}(\view_{i+1}(v),v,p).$
In a symmetric way, output a set $S_u$ on port $p$ at $u$.

\paragraph{\boldmath Defining $A_i$ as a function of $A_{i+\half}$.}

\begin{figure}[ht]
    \centering
    \includegraphics[width=0.65\linewidth]{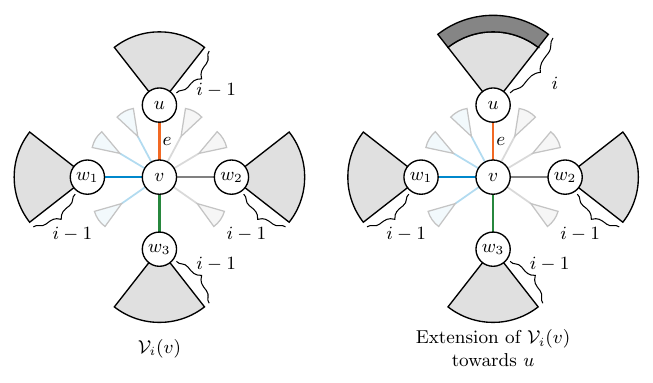}

    \par\vspace{0.5cm}

    \includegraphics[width=\linewidth]{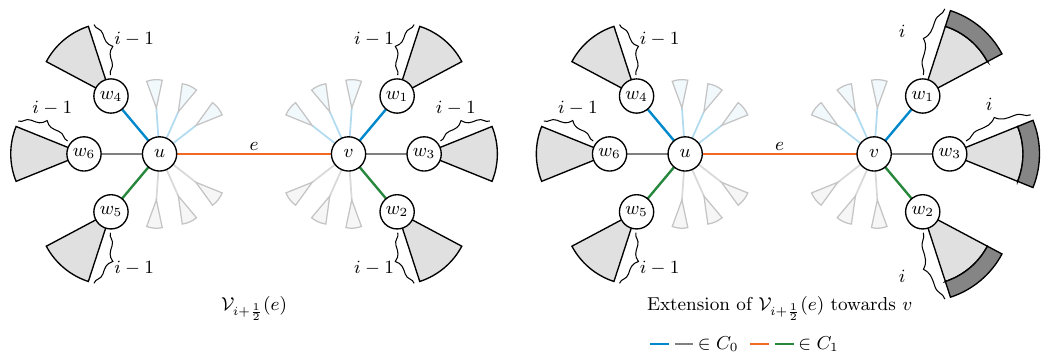}

    \caption{Illustration of views and their valid extensions
    in the ID graph $H$ for $\Delta=4$. 
    The figure on the top depicts one possible radius-$i$ view $\view_i(v)$ on the left
    and a valid extension towards $u$, yielding a
    radius-$(i+1/2)$ view $\view_{i+1/2}(e)$ of $e$ on the right.
    The bottom figure depicts one possible radius-$(i+1/2)$ view
    $\view_{i+1/2}(e)$ on the left and a valid extension of it
    towards $v$, yielding a radius-$(i+1)$ view
    $\view_{i+1}(v)$ of $v$ on the right.
    The light gray shaded regions rooted at the nodes $u$, $w_1$, $w_2$, $w_3$, $w_4$, $w_5$ and $w_6$ represent the respective
    radius-$(i-1)$ views restricted to the branches
    away from the center of the original view.
    The darker shaded regions represent the extended views. }
    \label{fig:view-extensions}
\end{figure}

Fix a view $\view_i(v)$.
For each port $p\in[\Delta]$, let $X_p$ be the set of valid extensions of $\view_i(v)$ at port $p$.
Evaluate $A_{i+\half}$ on each element of $X_p$, take the set obtained on the half-edge $(v,e)$ where $e$ is the $p$-colored edge incident on $v$ in the extension and let $S_p$ be the intersection of the resulting sets.
Output $S_p$ on the port $p$ of $v$.
That is, $A_i(\view_i(v),v,p) =\bigcap_{\view_{i+\half}(e)\in X_p}A_{i+\half}(\view_{i+\half}(e),v,p).$
\Cref{fig:view-extensions} illustrates these extensions.

\paragraph{Edge-disjointness property.}
As previously said, for $1\le i\le k$, $A_i$ and $A_{i-\half}$
are meant to be algorithms for $\WW(d_i,r_i)$, and $A_0$
is meant to be an algorithm for $\WW(d_0,r_0)$. We do \emph{not} claim that they satisfy the node constraint of $\WW(d_i,r_i)$, but we prove that they satisfy the edge constraint.

\begin{lemma}\label{lem:edge-disjoint}
    Assuming $A_k$ is a correct algorithm for $\WW(\Delta,1)$, all node algorithms $A_i$ with $0\leq i\leq k$ and all edge algorithms  $A_{i-\half}$ with $1\leq i\leq k$ satisfy the edge constraint of $\WW(d_i,r_i)$. 
\end{lemma}
\begin{proof}
	We just need to show that these algorithms always output disjoint sets on an edge. 
    We proceed by backward induction on $i$. The base case $i = k$ is assumed.  Suppose that the claim holds for $A_{i+1}$, where $0\le i<k$. We first prove it for $A_{i+\half}$. By contradiction, suppose that for some edge $e=\{u,v\}$, $A_{i+\half}$ outputs sets $S_v$ and $S_u$ on the half-edges of $e$, respectively, such that $S_v\cap S_u\neq\emptyset$. Fix a color $c\in S_v\cap S_u$. Recall that by the definition of $A_{i+\half}$, there exist valid extensions of $\view_{i+\half}(e)$ towards $v$ and $u$, respectively, on which $A_{i+1}$ outputs $c$ on the corresponding half-edges of $e$.
    By \Cref{lem:id-graph}, the properties of $H$ guarantee
    the $(k+1)$-views of $u$ and $v$ are both tree-like. Hence, any extension towards $u$ and any extension towards $v$ agree on the radius-$(i+\half)$ view around $e$, and the extended nodes outside this region have distinct IDs.
   Thus, the two extensions form a pair of compatible radius-$(i+1)$ views on which $A_{i+1}$ outputs non-disjoint sets on the two half-edges of $e$, a contradiction. 
    We now prove it for $A_i$.
 Consider two compatible radius-$i$ views $\view_i(v)$ and $\view_i(u)$, with a common extension $\view_{i+\half}(e)$, where $e=\{u,v\}$.
Since $A_i$ outputs the intersection of outputs of $A_{i+\half}$ over
all valid extensions, its outputs on the two half-edges of $e$ are subsets of the corresponding disjoint outputs
of $A_{i+\half}$ on $\view_{i+\half}(e)$. Since $A_{i+\half}$ is correct on the edges, we obtain that $A_i$ is also correct on the edges.
\end{proof}

\paragraph{Different degrees for different notions.}
We emphasize the distinction between the views used by $A_i$ and the half-edges on which the constraints are evaluated. 
\begin{itemize}
    \item When we consider views, all nodes there have degree $\Delta$, and each algorithm $A_i$ outputs a set of colors on \emph{all} edges. Also, the edge-disjointness property holds on all such edges.
    \item When we consider the validity of a solution, and in particular when we check whether the node constraint is satisfied on a node, we restrict to the edges with colors that appear in $C_{\le i}$. In other words, when checking if a witness exists, we check a subgraph of degree $d_i$: the correctness of $A_i$ for $\WW(d_i,r_i)$ requires a witness on the subgraph induced by colors in $C_{\le i}$, and when we say that $A_i$ \emph{fails}, we denote failure in this sense.
\end{itemize}

\subsection{\boldmath \texorpdfstring{$A_0$}{A0} fails almost everywhere}
Consider the algorithm $A_0$ just defined.
The input of $A_0$ is a node with some ID $x \in [N]$ and $\Delta$ incident edges with edge colors $1, \ldots, \Delta$. 
It will then assign, as output, a set of colors $A_0(x,p) \subseteq [q]$ on the incident half-edge of color $p$.
By \Cref{lem:edge-disjoint}, algorithm $A_0$ assigns disjoint sets to each edge.
Hence, if $H_p$ is the subgraph of our ID graph $H$ using only edges of color $p$, then 
\[
\forall x,y \in [N], \{x,y\} \in E[H_p] \Rightarrow A_0(x,p) \cap A_0(y,p) = \emptyset.
\]
We now show that this implies that $A_0$ fails to solve $\WW(d_0,r_0)$ on almost all possible IDs, i.e., $0$-hop views. 

\begin{lemma}\label{lem:zero-failure}
    Let $d_0 = \Delta/2$. Then, there exists a set $S \subseteq [N]$ such that 
    \[
    |S| \ge N(1-\frac{12 q \ln \Delta}{\Delta^2}),
    \]
    and such that, for all the IDs in $S$, $A_0$ assigns all half-edges with color $\le d_0$ the empty set, that is,
    \[
     \forall x \in S ~ \forall p \in [d_0] : A_0(x,p) = \emptyset.
    \]
    As a consequence $A_0$ fails to output a correct solution to $\WW(d_0,r_0)$ on each such $x$ for any $0<r_0 \le d_0$.
\end{lemma}
\begin{proof}
    We use two different notions of color:
    \begin{itemize}[noitemsep]
        \item $p \in [d_0]$ is an \textbf{input edge color}, identifying a port of a node.
        \item $c \in [q]$ is an \textbf{output color}, which is in a set of colors that $A_0$ assigns on a half-edge.
    \end{itemize}
    The proof has two steps. First, we show that all nodes which output the same color on the same port form an independent set. Then we use the fact that $H$ has small independence number to show that almost all nodes output nothing at all.
    
    \paragraph{Colors on ports imply independent sets.}
    Fix an output color $c \in [q]$ and a port $p \in [d_0]$. We show that the nodes with ID $x \in [N]$, such that $c \in A_0(x,p)$, form an independent set of $H_p$.

    Assume for a contradiction that there are two IDs $x,y \in [N]$, with $c \in A_0(x,p)$ and $c \in A_0(y,p)$ and there is a $p$-colored edge between them in $H$. This would contradict the fact that $A_0$ outputs disjoint sets on the two halves of an edge.
    We thus get
    \[
    I(p,c) = \{x \in [N] \mid c \in A_0(x,p)\} \text{ is an independent set in } H_p.
    \]
    By \Cref{lem:id-graph} we get that 
    \[
    |I(p,c)| \le \alpha(H_p) \le \frac{8N\ln(\Delta^3)}{\Delta^3},
    \]
    where $\alpha$ denotes the independence number.

    \paragraph{Small independent sets imply empty ports.}
    We use this to bound the number of IDs that have \emph{even a single output color on any one of their ports}.
    \[
    B = \{x \in [N] \mid \exists c\in [q], p\in [d_0] : c \in A_0(x,p)\}.
    \]
    Observe that each such node of $B$ must be in at least one independent set $I(p,c)$ for some $p,c$.
    \[
    |B| \le \sum_{p = 1}^{d_0} \sum_{c = 1}^{q} |I(p,c)| \le \frac{\Delta}{2} \cdot q \cdot \frac{8N\ln(\Delta^3)}{\Delta^3} = \frac{12 N q\ln(\Delta)}{\Delta^2}.
    \]
    Clearly, for all IDs not in $B$, we have that $A_0$ outputs the empty set on all incident edges with a color $\le d_0$. This proves the statement.

    For the extra consequence, notice that for any ID $x \in [N] \setminus B$, all colors are missing on all ports of colors $\le d_0$. Hence, there cannot be a nonempty witness of any size $\le d_0$ for $x$. So, for any valid $r$ parameter $0< r \le d_0$, the output on $x$ is invalid for $\WW(d_0, r)$.
\end{proof}

\section{Backward pass}\label{sec:backward-pass}

The goal of this section is to prove \Cref{thm:ak-fails}, which, roughly speaking, states that any algorithm for coloring with $O(\Delta)$ colors and runtime $o(\log \Delta/\log \log \Delta)$ fails on some instance.
To this end, we will recursively construct families $\view_0, \view_1, \dots$ of views, where, as before, each family $\view_i$ contains precisely one view $\view_i(v)$ for each node $v \in V(H)$.
These families can be seen as a collection of ``bad instances'' for the algorithms $A_i$ defined in \Cref{sec:forward}: we will show in the proof of \Cref{lem:backward-recursion} that the number of views in $\view_{i + 1}$ on which $A_{i + 1}$ fails is not much smaller than the number of views in $\view_i$ on which $A_i$ fails.
(Here, we say that \emph{a $j$-round algorithm fails on a radius-$j$ view centered at a node $v$} if the algorithm produces an output on the half-edges incident to $v$ that does not satisfy the condition of the node constraint of $\WW(d_j,r_j)$.)
This bound on the ``failure decrease'' together with the ``large'' failure of $A_0$ established in \Cref{lem:zero-failure} then enables us to show that for any $k \in o(\log \Delta/\log \log \Delta)$, algorithm $A_k$ is still not failure-free on our family $\view_k$.
From the fact that $A_k$ still fails on some view in $\view_k$ we can then straightforwardly derive the aforementioned main result \Cref{thm:ak-fails}.

\subsection{Construction of bad instances}

In this section, we will describe the construction of the ``bad instances'' $\view_0, \view_1, \dots$ and use them to prove \Cref{lem:backward-recursion}, which asserts the aforementioned bound on the failure decrease and is formally stated in the following. Note that \Cref{lem:backward-recursion} relies on the notion of \emph{$i$-compatibility} which we will explain after stating the lemma.

\begin{lemma}\label{lem:backward-recursion}
    Let $0\le i < k$ and assume there exists a family $\view_i$ that is $i$-compatible such that $A_i$ fails on at least $f$ views in $\view_i$. Then, there exists a family $\view_{i+1}$ that is $(i+1)$-compatible such that $A_{i+1}$ fails on at least
    \[
     f - \frac{16 q N r_{i+1} \ln h }{ r_i h}
    \]
    views in $\view_{i+1}$, where $h = \Delta / (2k)$.
\end{lemma}

\begin{figure}[h]
    \centering
    \includegraphics[width=0.85\linewidth]{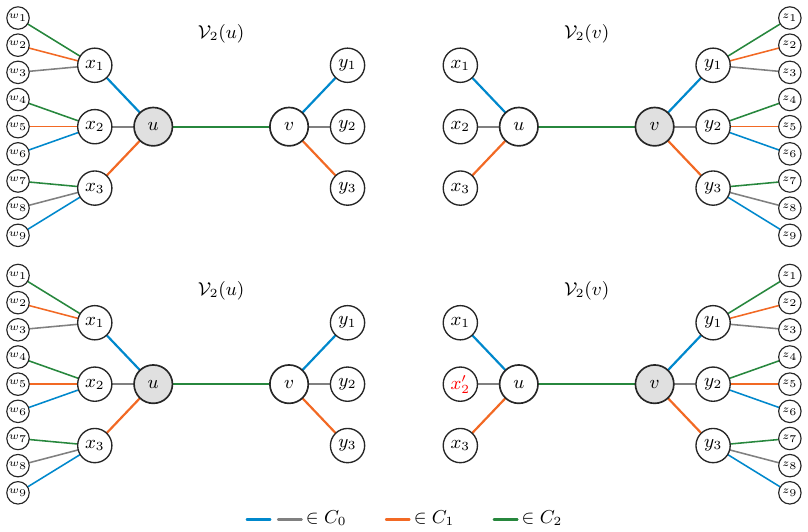}

    \caption{Illustration of $2$-compatibility for $\Delta=4$ and $k=2$.
The edge $e=\{u,v\}$ has a color from $C_2$.
In the top row, the views $\mathcal V_2(u)$ and $\mathcal V_2(v)$ agree.
In the bottom row, the views disagree on the
identifier of the neighbor of $u$ along the gray edge
($x_2'$ instead of $x_2$), thereby violating $2$-compatibility.
For simplicity, we use $\Delta=4$, independently of the
parameter assumptions of \cref{lem:id-graph}.}
    \label{fig:compatibility}
\end{figure}

For technical reasons, it is important that the views of neighboring nodes in the families of views considered in \Cref{lem:backward-recursion} are reasonably consistent with each other, which we capture by the notion of $i$-compatibility defined as follows.
Recall that, for $i \geq 1$, two radius-$i$ views $\view_i(u) = (u, G_u)$ and $\view_i(v) = (v, G_v)$ of neighboring nodes $u, v \in V(H)$ connected by an edge $e$ in $H$ are said to agree if $(e, G_u \cap G_v)$ is a radius-$(i - 1/2)$ view of $e$ (i.e., if the two views are identical when restricted to the nodes and edges that are contained in the full radius-$i$ neighborhoods in $H$ of \emph{both} $u$ and $v$).
Recall further that, for $i = 0$, any two radius-$i$ views centered at nodes $u, v$ are said to agree if $u$ and $v$ are neighbors in $H$.
We say that a family $\view_i$ consisting of views of radius $i$ (one for each node of $H$) is $i$-compatible if, for any edge $e = \{ u, v \}$ in $H$ whose color is in $C_{\geq i}$, the views $\view_i(u)$ and $\view_i(v)$ agree.
See \Cref{fig:compatibility} for an illustration of the notion of $i$-compatibility.

We will prove \Cref{lem:backward-recursion} at the end of the current section.
However, to facilitate this proof, we will first collect some ingredients: in particular, we will define the aforementioned families $\view_0, \view_1, \dots$ that we will make use of in the proof and other useful objects and we will prove a number of helpful lemmas.
Unfortunately, the construction of the views is closely intertwined with some of the insights we collect along the way; therefore, to keep the exposition as accessible as possible, we will first fix some parts of the definition of the views, then collect some insights, and then finish the definition.
Let us elaborate on our approach in more detail in the following high-level overview.
While some of the choices made in the high-level overview may seem arbitrary, we elaborate on the intuition behind these choices subsequently.

\paragraph{High-level overview of the construction of our families of views.}
We define the families $\view_0, \view_1, \dots$ of views recursively.
The definition of $\view_{i + 1}$ depends on both $\view_i$ and the algorithms defined in  \Cref{sec:forward}, in particular $A_i$ and $A_{i + 1/2}$.
More precisely, to define $\view_{i + 1}$, we define for each node $v \in V(H)$ the view $\view_{i + 1}(v)$ in the following manner.
Let $E$ denote the set of edges incident to $v$ in $\view_i(v)$ (where we will provide a separate definition for the case $i = 0$, as the radius-$0$ view $\view_0(v)$ will not contain any edges).
We first define, for each edge $e \in E$, a radius-$(i + 1/2)$ view centered at $e$ that is a valid extension of $\view_i(v)$.
Then, we ``glue'' the obtained radius-$(i + 1/2)$ views together: the view $\view_{i + 1}(v)$ will simply be defined as the radius-$(i + 1)$ view of $v$ (containing all edges from $E$) that is a valid extension of each of the radius-$(i + 1/2)$ views centered at an edge from $E$.
As all of these radius-$(i + 1/2)$ views are valid extensions of the common restriction $\view_i(v)$ (and $H$ is defined to have high girth), view $\view_{i + 1}(v)$ is well-defined.

Since the second step of this approach, i.e., gluing the radius-$(i + 1/2)$ views together, does not entail any choice, the only step left to fully define $\view_{i + 1}(v)$ is to specify how the radius-$(i + 1/2)$ views of the edges in $E$ are defined.
We perform this specification as follows (still on a high level).

\begin{enumerate}
	\item Let $E_{>i} \subseteq E$ denote the set of those edges in $E$ that have a color contained in $C_{>i}$. We first define the desired radius-$(i + 1/2)$ views centered at edge $e$ only for the edges $e \in E_{>i}$.
	\item Then, based on the outputs that algorithm $A_{i + 1/2}$ would produce on the edges $e \in E_{>i}$ when executed on the defined radius-$(i + 1/2)$ views centered at $e$, we define a set $Z_v$ of colors that we later show to have two useful properties.
	\item The definition of the radius-$(i + 1/2)$ view centered at edges $e \notin E_{>i}$ will depend on whether $A_i$ fails on $\view_i(v)$ and whether $Z_v$ is ``small'', i.e., $|Z_v| \leq r_i$, or ``large'', i.e., $|Z_v| > r_i$. If $A_i$ does not fail on $\view_i(v)$ or $Z_v$ is large, then define the radius-$(i + 1/2)$ views centered at edges $e \notin E_{>i}$ as arbitrarily fixed valid extensions of $\view_i(v)$ (w.r.t.\ the respective edge $e$).
	\item Finally, if $A_i$ fails on $\view_i(v)$ and $Z_v$ is small, then define the radius-$(i + 1/2)$ views centered at edges $e \notin E_{>i}$ via some elaborate procedure.
\end{enumerate}

This concludes the high-level description of how we define $\view_{i + 1}(v)$.
Before going through Steps 1--4 in detail, we would like to provide some intuition highlighting the reasoning behind some of the choices made in the above approach.

\paragraph{Some intuition.}
The goal of the recursive definition of $\view_0, \view_1, \dots$ is to provide families of views that satisfy the recursive statement made in \Cref{lem:backward-recursion} (and thereby enable us to prove \Cref{lem:backward-recursion}).
To this end, we would like to argue that, for many of the $v \in V(H)$ for which algorithm $A_i$ fails on $\view_i(v)$, also algorithm $A_{i + 1}$ fails on $\view_{i  + 1}(v)$.
It turns out that the set $Z_v$ of colors mentioned in our high-level overview is quite useful for such an argument as it has two useful properties:
\begin{itemize}
	\item If $Z_v$ is small, i.e., $|Z_v| \leq r_i$, then the following holds: If $A_i$ fails on $\view_i(v)$, then also $A_{i + 1}$ fails on $\view_{i  + 1}(v)$ (when defining the views $\view_{i + 1}(v)$ suitably following our outline).
	\item The number of nodes $v$ for which $Z_v$ is large, i.e., for which $|Z_v| > r_i$ holds, is small.
\end{itemize}
In fact, these two properties enable us to conduct the aforementioned argument as follows.
If $A_i$ fails on $\view_i(v)$ for some node $v$, then $A_{i + 1}$ also fails on $\view_{i + 1}(v)$ unless $|Z_v| > r_i$.
However, $|Z_v| > r_i$ is true for only few nodes $v \in V(H)$; hence for many of the $v \in V(H)$ for which algorithm $A_i$ fails on $\view_i(v)$, also algorithm $A_{i + 1}$ fails on $\view_{i  + 1}(v)$.

\paragraph{\boldmath Step 0: defining $\view_0$.}
Now we are essentially ready to go through Steps 1--4 in detail, while also collecting useful insights as formal lemmas along the way.
However, to bootstrap the recursive definition of the $\view_i$, we first need to define $\view_0$.
We also need to define, for each node $v \in V(H)$, the set $E$ for the case $i = 0$ (which we already defined for $i > 0$ in the high-level overview).

The definition of $\view_0$ is straightforward (as there is only one choice for a $0$-round view centered at a node): each contained view $\view_0(v)$ simply consists of the node $v$ itself.
Moreover, for $i = 0$, we define, for each node $v \in V(H)$, the set $E$ as the set of ports at $v$.
In this case, choosing a view centered at a port from $E$ means choosing a valid extension of $\view_0(v)$ at port $p$.
The chosen extension then determines the edge at that port.

\paragraph{\boldmath Step 1: defining radius-$(i + 1/2)$ views for edges of large colors.}
Fix some node $v \in V(H)$ and some $i \geq 0$, and recall the definition of $E$ and $E_{> i}
$.
As explained in the high-level overview, for defining $\view_{i + 1}(v)$ it suffices to define the radius-$(i + 1/2)$ views centered at the edges in $E$.
For each $e \in E$, let us denote by $\view^v_{i + 1/2}(e)$ the radius-$(i + 1/2)$ view centered at $e$ that we will define.
(The superscript $v$ here indicates that $\view^v_{i + 1/2}(e)$ is the view centered at $e$ that we will use for the definition of $\view_{i+1}(v)$; if $i\geq 1$, there is also a---possibly different---view $\view^u_{i + 1/2}(e)$ centered at $e$ that we will use for the definition of $\view_{i + 1}(u)$, where $u$ denotes the other endpoint of edge $e = \{ u, v \}$.)

As outlined before, in Step 1 we define $\view^v_{i + 1/2}(e)$ for each edge $e \in E_{> i}$ (i.e., for each edge $e \in E$ that has a color from $C_{>i}$).
We do so by simply defining $\view^v_{i+1/2}(e)$ as $\view_i(v) \cup \view_i(u)$.
Since $\view_i$ is $i$-compatible, this is well-defined.
Moreover, even though at this point $\view_{i + 1}(v)$ is far from fully defined yet, the definition of $\view^v_{i+1/2}(e)$ (together with the high-level outline of the future definitions of $\view^v_{i+1/2}(e)$ for edges $e \in E \setminus E_{> i}$) already straightforwardly implies the following observation.

\begin{observation}\label{obs:i-compatible}
	$\view_{i+1}$ is $(i+1)$-compatible. 
\end{observation}

\paragraph{\boldmath Step 2: defining the color set $Z_v$.}
Recall that whether $A_{i + 1}$ fails on $\view_{i + 1}(v)$ only depends on the output of $A_{i + 1}$ on the (half-)edges in $\view_{i + 1}(v)$ incident to $v$ that have a color from $C_{\leq i + 1}$.
Moreover, for the respective output to be correct, informally speaking, $A_{i + 1}$ is required to ``produce a witness'' on those (half-)edges.
Observe that the choices made in Step 1, which fix $\view^v_{i+1/2}(e)$ for each $e \in E_{> i}$, already uniquely determine the output of $A_{i + 1/2}$ on edge $e$ for each $e \in E_{> i}$ and therefore also in particular for each edge $e \in E_{> i}$ that has a color from $C_{i + 1}$.
As $A_{i + 1}$ and $A_{i + 1/2}$ are closely related, from the choices made in Step 1 we can also already infer some (limited) information about the output of $A_{i + 1}$ on edges with a color from $C_{i + 1}$ when $A_{i + 1}$ is executed on (the not yet fully defined view) $\view_{i + 1}(v)$.
In particular, we can use this information to rule out certain color sets as witnesses that $A_{i + 1}$ may produce.
More precisely, we can determine a collection of colors for which we can prove that none of the colors in the collection can be contained in a witness.

To make this connection formal, we define a color set $Z_v$ (which will consist of the colors that we \emph{cannot} yet rule out as being contained in a witness) as follows.
For $d_i < p \le d_{i+1}$, let $e_p$ be the edge with input color $p$ at $v$ (i.e., the edges $e_p$ are precisely the edges with color from $C_{i + 1}$).
Define $L_{v,p}$ as the color set $A_{i+1/2}$ assigns to half-edge $(v,e_p)$ when executed on the fixed view $\view^v_{i+1/2}(e_p)$.
Now, for each color $c \in [q]$, we check how many of the obtained sets contain $c$.
We define $Z_v$ as the set of colors that are missing from fewer than $r_{i+1}$ sets.
Formally, we define: 
\begin{align*}
	Z_v \coloneqq \bigl\{c\in[q]\;\big|\;\#\{p:d_i<p\le d_{i+1},\ c\notin L_{v,p}\}<r_{i+1}\bigr\}.
\end{align*}

Before continuing to the next step of our construction outline, we collect some properties of $Z_v$ (in connection with our overall construction).
To begin with, we prove the following observation, which states that colors that are not contained in $Z_v$ cannot be part of the witness that $A_{i + 1}$ must be able to produce when providing a correct output.

\begin{observation}
	\label{obs:ZvWitness}
	Let $\view_{i + 1}(v)$ be the view that will be fully defined at the end of this section (about which, at this point, we only know that it is consistent with the choices made in Step 1 and conforming to the high-level outline of our construction of the families of views). Let $c$ be a color \emph{not} contained in $Z_v$ and assume that $A_{i + 1}$ does not fail on $\view_{i + 1}(v)$. Let $W \subseteq [q]$ be a nonempty witness certifying the correctness of the output of $A_{i + 1}$ at $v$ w.r.t.\ problem $\WW(d_{i+1},r_{i+1})$. Then $c \notin W$.
\end{observation}
\begin{proof}
Suppose for a contradiction that $c \in W$.
Since $c\notin Z_v$, there are at least $r_{i+1}$ colors $d_i < p \leq d_{i + 1}$ such that $c\notin L_{v,p}$, by the definition of $Z_v$.
Hence, due to the fact that $c \in W$, there are at least $r_{i + 1}$ edges $e$ of a color from $C_{i + 1}$ incident to $v$ in $\view_{i + 1}(v)$ on which $A_{i + 1/2}$ outputs a set that does not contain $W$ as a subset (when $A_{i + 1/2}$ is executed on $\view^v_{i + 1/2}(e)$).
By the definition of $A_{i + 1/2}$ (as a function of $A_{i + 1}$) and the fact that each of those radius-$(i + 1/2)$ views $\view^v_{i + 1/2}(e)$ is a restriction of $\view_{i + 1}(v)$, the set that $A_{i + 1}$ outputs on any edge $e$ of a color from $C_{i + 1}$ is a subset of the set that $A_{i + 1/2}$ outputs on the same edge.
Therefore, on at least $r_{i + 1}$ edges of a color from $C_{i + 1}$ incident to $v$ in $\view_{i + 1}(v)$, algorithm $A_{i + 1}$ outputs a set that does not contain $W$ as a subset (when executed on $\view_{i + 1}(v)$).
This contradicts the condition of the node constraint, requiring that at most $|W|-1\le r_{i+1}-1$ of the sets $A_{i + 1}$ outputs fail to contain $W$ as a subset.
\end{proof}

Next, we show that if $Z_v$ is small and $A_i$ fails on $\view_i(v)$, it is possible to choose the radius-$(i + 1/2)$ views in Step 4 so that $A_{i + 1}$ fails on $\view_{i + 1}(v)$.

\begin{lemma}\label{lem:small-zv}
	Let $v \in V(H)$ be a node such that $A_i$ fails on $\view_i(v)$ and $|Z_v| \leq r_i$. Then, there exists a way to define the radius-$(i + 1/2)$ views centered at the edges $e \notin E_{> i}$ such that $A_{i + 1}$ fails on $\view_{i + 1}(v)$ (and all of the newly defined  radius-$(i + 1/2)$ views are indeed valid extensions of $\view_i(v)$).
\end{lemma} 
\begin{proof}
	Note that $\view_{i + 1}(v)$ is uniquely determined by the choices made in the lemma statement and Step 1; hence the lemma statement is well-defined.

	To find the desired radius-$(i + 1/2)$ views, we start by constructing the following auxiliary bipartite graph $G = (B \sqcup Z_v, E(G))$.
	On side $B$ of the bipartition, we have a node for each half-edge incident to $v$ with color from $C_{\le i}$.
	On the other side, we have one node for each color in $Z_v$.
	Observe that $|B|=d_i$.
	Connect $p \in B$ with $c \in Z_v$ if the set that $A_i$ outputs on half-edge $p$ does not contain color $c$.
	Since $A_i$ fails on $\view_i(v)$, by definition of the witness problem $\WW(d_i,r_i)$, the output of $A_i$ on the half-edges incident to $v$ cannot ``contain a witness''.
	Since $|Z_v|\le r_i$, it follows that, for every $W\subseteq Z_v$, there are at least $|W|$ half-edges in $B$ on which the output of $A_i$ does not contain $W$ as a subset.
	Equivalently, the neighborhood of $W$ in $G$ has cardinality at least $|W|$. 
	Hence, we can apply Hall's theorem to obtain a matching $M$ in $G$ that matches all nodes of $Z_v$.
	Let $E_M$ denote the set of edges $e$ incident to $v$ in $\view_i(v)$ for which the half-edge $e_v$ is matched in $M$.
	(In the case of $i = 0$, instead of fixing edges, fix ports, and conduct the remaining proof analogously.)

	Now, consider any arbitrary edge $e \in E_M$ and let $c$ denote the color from $Z_v$ that the half-edge $e_v$ is matched to in $M$.
	We define $\view^v_{i + 1/2}(e)$ to be an (arbitrary) valid extension of $\view_i(v)$ such that $A_{i + 1/2}$, when executed on $\view^v_{i + 1/2}(e)$, outputs a color set at $e_v$ that does not contain $c$.
	Note that such an extension must exist because the set that $A_i$ outputs at $e_v$ does not contain $c$ (by the definition of our bipartite graph $G$) and the set that $A_i$ outputs at $e_v$ is the intersection of the sets that $A_{i + 1/2}$ outputs at $e_v$ when executed on all valid extensions of $\view_i(v)$ at $e$ (by the definition of $A_i$ as a function of $A_{i + 1/2}$).

	For each edge $e \notin E_M \cup E_{> i}$, define $\view^v_{i + 1/2}(e)$ to be an (arbitrary) valid extension of $\view_i(v)$.
	This completes the desired definition of the radius-$(i + 1/2)$ views centered at the edges $e \notin E_{> i}$.
	In the following, we show that the definition indeed ensures that $A_{i + 1}$ fails on $\view_{i + 1}(v)$.

	To this end, it suffices to show that there is no nonempty witness of size at most $r_{i + 1}$ certifying the correctness of the output of $A_{i + 1}$ at $v$ w.r.t.\ problem $\WW(d_{i+1},r_{i+1})$.
	Hence, consider any nonempty subset $W \subseteq [q]$ with $|W| \leq r_{i + 1}$.
	We will show that $W$ is not a witness as specified above.

	Observe first that if $W$ contains a color that is not contained in $Z_v$, then, by \Cref{obs:ZvWitness}, $W$ cannot be a witness.
	Therefore, assume that $W$ does not contain such a color, i.e., $W \subseteq Z_v$.
	By the definition of the radius-$(i + 1/2)$ views centered at the edges $e \in E_M$, we know that, for each color $c \in W$, there is a distinct half-edge $p$ incident to $v$ in $\view_{i + 1}(v)$ such that $A_{i + 1/2}$ (when executed on $\view^v_{i + 1/2}(e)$ where $e$ is the edge containing $p$) outputs a color set at $p$ that does not contain $c$.
	Observe further that the output of $A_{i + 1}$ on $p$ (when $A_{i + 1}$ is executed on $\view_{i + 1}(v)$) is a subset of the output of $A_{i + 1/2}$ on $p$ (when $A_{i + 1/2}$ is executed on $\view^v_{i + 1/2}(e)$) due to the definition of $A_{i + 1/2}$ as a function of $A_{i + 1}$.
	Hence, we obtain that for each color $c \in W$, there is a distinct half-edge $p$ incident to $v$ in $\view_{i + 1}(v)$ such that $A_{i + 1}$ outputs a color set at $p$ that does not contain $c$.
	By the definition of a witness, this implies that $W$ is not a witness w.r.t.\ problem $\WW(d_{i+1},r_{i+1})$.
\end{proof}

As the final lemma stating a property of $Z_v$, we show that for many nodes $v \in V(H)$, set $Z_v$ is small.

\begin{lemma}\label{lem:large-zv}
	Let $X \subseteq V(H)$ denote the set of nodes $v$ satisfying $|Z_v| > r_i$.
	Then $|X| \leq 16 q N r_{i+1} \ln h / (r_i h)$.
\end{lemma}
\begin{proof}
	Consider any arbitrary color $c \in [q]$, and let $U_c$ denote the set of nodes $v \in V(H)$ such that $c \in Z_v$.
	Consider the subgraph $G$ of $H$ consisting of the nodes of $U_c$ and all edges of colors from $C_{i+1}$ connecting these nodes.
	Orient the edges of $G$ such that, for any edge $e = \{u,v\}$ oriented from $u$ to $v$, the set of colors that $A_{i + 1/2}$ outputs at $e_u$ (when executed on the $\view^u_{i + 1/2}(e)$ defined in Step 1) does not contain $c$.
	Such an orientation must exist, by \Cref{lem:edge-disjoint} and the fact that $\view^u_{i + 1/2}(e) = \view^v_{i + 1/2}(e)$ (due to the choices made in Step 1).

	By the definition of $Z_v$, each node of $G$ has at most $r_{i+1} - 1$ outgoing edges.
	Hence, the average degree of $G$, and of any subgraph of $G$, is at most $2(r_{i+1} - 1)$.
	This implies that we can repeatedly do the following until we obtain an empty graph: select a node of degree at most $2(r_{i+1} - 1)$ and remove the node together with its neighboring nodes (and all edges incident to those nodes).
	Note that the selected nodes form an independent set on $G$.
	By \Cref{lem:id-graph}, we know that $G$ has independence number $\alpha \le 8 N \ln(h) / h$.
Since each selected node had degree at most $2(r_{i+1} - 1)$ when selected, it follows that $|U_c| \le (2(r_{i+1} - 1) + 1)\alpha \le  16 r_{i+1} N \ln(h) / h$. By considering all colors, we obtain that at most $16 q N r_{i+1} \ln h / (r_i h)$ nodes $v$ satisfy $|Z_v| > r_i$. Hence, the claim follows.
\end{proof}

This concludes our collection of lemmas about $Z_v$.
We will now use (one of) the obtained insights to finish our definition of $\view_{i + 1}(v)$.

\paragraph{\boldmath Steps 3 and 4: defining radius-$(i + 1/2)$ views for edges of small colors.}
Recall the case distinction governing for which nodes $v$ the views $\view^v_{i + 1/2}(e)$ for the edges $e \notin E_{> i}$ are defined in Step 3 and for which nodes these views are defined in Step 4.
For the views defined in Step 3, there is nothing to specify: the high-level overview already provides the full definition.
For the views defined in Step 4 (i.e., in the case where $A_i$ fails on $\view_i(v)$ and $Z_v$ is small), we will make use of \Cref{lem:small-zv} (which makes the ``elaborate procedure'' mentioned in the high-level overview quite simple): we define the radius-$(i + 1/2)$ views centered at the edges $e \notin E_{> i}$ in an arbitrary way that guarantees that $A_{i + 1}$ fails on $\view_{i + 1}(v)$.
Such a way exists by \Cref{lem:small-zv}.

This concludes the definition of $\view_{i + 1}(v)$ since $\view_{i + 1}(v)$ is fully specified by defining $\view^v_{i + 1/2}(e)$ for all $e \in E$.
What is left is to prove \Cref{lem:backward-recursion}.

\begin{proof}[Proof of \Cref{lem:backward-recursion}]
	We show that the family $\view_{i + 1}$ defined in this section satisfies the properties stated in \Cref{lem:backward-recursion}.
	The $(i + 1)$-compatibility of $\view_{i + 1}$ follows from \Cref{obs:i-compatible}.
	Moreover, our construction of $\view_{i + 1}$ together with \Cref{lem:small-zv} implies that any node $v$ such that $A_i$ fails on $\view_i(v)$ but $A_{i + 1}$ does not fail on $\view_{i + 1}(v)$ satisfies $|Z_v| > r_i$.
	Since \Cref{lem:large-zv} implies that there are at most $16 q N r_{i+1} \ln h / (r_i h)$ nodes $v \in V(H)$ satisfying $|Z_v| > r_i$, the lemma statement follows.
\end{proof}

\subsection{Fast algorithms fail}

We are now ready to prove the main result of \Cref{sec:backward-pass}.

\begin{theorem}\label{thm:ak-fails}
    Let $A$ be a deterministic $k$-round algorithm for $q$-coloring on graphs of size $n \ge  N = 2\Delta^{32k}$, and assume $1\le k \le \log \Delta / (32 \log \log \Delta)$, $q \le c \Delta$ for some constant $c > 0$. Assume that $\Delta$ is at least some large-enough constant.
    Then, there exists a radius-$(k+\half)$ view, with IDs from $[N]$ where $A$ fails.
\end{theorem}
\begin{proof}
    Let $A_k$ be the algorithm that we defined as a function of $A$. By construction, it does not fail on nodes.
    For each edge $e = \{u,v\}$ in $H$, enumerate all possible views of radius $(k+\half)$ from $H$ centered at $e$, and apply $A_k$ on the two endpoints. If $A_k$ fails on $e$, the claim follows.

    Suppose for a contradiction that $A_k$ did not fail in any test.
    For $k \le \log \Delta / (32 \log \log \Delta)$, we obtain that $r_0 = b^k \le \Delta/2 = d_0$. Hence, we can apply \Cref{lem:zero-failure} and get that, on the views from $\view_0$, $A_0$ fails on at least $N(1-\frac{12 q \ln \Delta}{\Delta^2}) \in \Omega(N)$ nodes.
    We then apply \Cref{lem:backward-recursion} iteratively. At each step $i$, the number of failing views decreases by at most $16 q N r_{i+1} \ln h / (r_i h) = 16 q N \ln h / (hb)$. Hence, the total decrease over all steps is at most $16 k q N \ln h / (hb) \le 32 k^2 q N \ln (\Delta) / (\Delta b) \le 32 c k^2 N \ln (\Delta) / b$, which is in $o(N)$ as $\Delta \rightarrow \infty$. Hence, $A_k$ fails on at least one view of $\view_k$, but this contradicts the fact that $A_k$ never fails on nodes by construction.
\end{proof}

\section{LOCAL lower bound}

\begin{theorem}\label{thm:det-lb}
    Any deterministic LOCAL algorithm that solves $q$-coloring, for $q \in O(\Delta)$, requires $\Omega\Big(\min\Big\{\frac{\log \Delta}{\log \log \Delta},\log_\Delta n\Big\}\Big)$ rounds. 
\end{theorem}
\begin{proof}
    Let $A$ be an algorithm for $q$-coloring, and assume for a contradiction that it has runtime $k \le \frac{1}{64}\min\big\{\frac{\log \Delta}{\log \log \Delta}, \log_\Delta n \big\}$.
    The special case $k=0$ is trivially impossible: since the number $n^3$ of IDs is much larger than the color space $q$, there must be at least two IDs outputting the same color on some port $p$ in 0 rounds. By arranging them next to each other at this port, we get an invalid output.
    
    Observe that the assumption on $k$ implies $1 \le k \le \frac{1}{32}\frac{\log \Delta}{\log \log \Delta}$ and $n \ge 2\Delta^{32k}$. 
    Hence, we can apply \Cref{thm:ak-fails}, obtaining a radius-$(k+\half)$ view, with IDs from $[N]$, where $A$ fails on the central edge. This view contains $x \le N$ nodes, and by the girth property in \Cref{lem:id-graph} it is a tree. This view can be extended into a graph $G$ of $n$ nodes with IDs from $[n]$, such that the nodes incident to the central edge see the same view:
    \begin{itemize}
        \item First, attach $\Delta-1$ leaf nodes to each leaf of the tree, and color the new edges properly. By the definition of $N$ and the assumption on $k$, the constructed tree still has at most $N$ nodes.
        \item Then, add a path (of suitable length) to an arbitrary leaf of this new tree, to get a graph of exactly $n$ nodes. Again, color the new edges properly.
    \end{itemize}  
    This contradicts the correctness of $A$.
\end{proof}

By picking $\Delta = \lceil2^{\sqrt{\log n \log \log n}}\rceil$, we obtain the following corollary.
\begin{corollary}
    Any deterministic LOCAL algorithm that solves $q$-coloring, for $q \in O(\Delta)$, requires $\Omega\Big(\sqrt{\frac{\log n}{\log \log n}}\Big)$ rounds.
\end{corollary}

\begin{theorem}
    Any randomized LOCAL algorithm that solves $q$-coloring with probability at least $1- 1/n$, for $q \in O(\Delta)$, requires $\Omega\Big(\min\Big\{\frac{\log \Delta}{\log \log \Delta},\log_\Delta \log n\Big\}\Big)$ rounds, even with shared randomness.
\end{theorem}
\begin{proof}
    By \cite{dahal-d-amore-etal-2023-brief-announcement-distributed,chang-kopelowitz-pettie-2016-an-exponential-separation} it is known that, for any locally checkable problem $\Pi$, $T_{\mathrm{rand}}(n,\Delta) \in \Omega(T_{\mathrm{det}}(\lfloor\sqrt{\log_2 n}\rfloor,\Delta))$, where $T_{\mathrm{rand}}$ and $T_{\mathrm{det}}$ are, respectively, the randomized and deterministic complexities of $\Pi$ as a function of the graph size and its maximum degree.
    The same comparison holds with shared randomness~\cite[Theorem~V.3]{ghaffari-kuhn-uitto-2019-conditional-hardness-results}.
    The problem of computing a $q$-coloring is locally checkable (the validity of a solution can be inspected by checking each radius-$1$ neighborhood). Hence, the claim follows from \Cref{thm:det-lb}.
\end{proof}
By picking $\Delta = \lceil2^{\sqrt{\log \log n \log \log \log n}}\rceil$, we obtain the following corollary.
\begin{corollary}
    Any randomized LOCAL algorithm that solves $q$-coloring with probability at least $1- 1/n$, for $q \in O(\Delta)$, requires $\Omega\Big(\sqrt{\frac{\log \log n}{\log \log \log n}}\Big)$ rounds.
\end{corollary}

\section*{AI methodology}

This proof was discovered by LLMs; the breakthrough result was by OpenAI GPT-6 running in Codex, and further simplifications were discovered by GPT-6.2. However, while the idea is by LLMs, this paper is written by humans, for humans.

\section*{Acknowledgments}
Funded by the European Union. Views and opinions expressed are however those of the author(s) only and do not necessarily reflect those of the European Union or the European Research Council Executive Agency.
Neither the European Union nor the granting authority can be held responsible for them.
This work is supported by ERC grant (OLA-TOPSENS, 101162747).
This work is supported by ERC grant (DistQuant, 101266668). 
This research was funded in whole or in part by the Austrian Science
Fund (FWF) \url{https://doi.org/10.55776/DOC183}, \url{https://doi.org/10.55776/P36280}, \url{https://doi.org/10.55776/I6915}. For open access purposes, the authors have applied a CC BY public copyright license to any author-accepted manuscript version arising from this submission.
This work is supported by MUR, Fondo Italiano per la Scienza - FIS-2024-03606 (FIS3) - A Robust Theory of Distributed Computation (RobDisC), CUP D53C25002470001
Francesco d'Amore is supported by the project under Decreto MUR n.~47/2025 (CUP D13C25000750001).

\bibliographystyle{alphaurl}
\bibliography{da}

\appendix
\section{Constructing the ID graph}\label{sec:id-graph}
We give a fully self-contained proof of \Cref{lem:id-graph}. It is already known that by combining random perfect matchings one can obtain both high girth and small independence numbers with good probabilities. We adjust the construction from \cite{brandt-chang-etal-2022-local-problems-on-trees-from-the} using an Erdős--Sachs-style \cite{erdos-sachs-1963-regulare-graphen-gegebener} repair step to give exactly what we need.
\begin{proof}[Proof of \Cref{lem:id-graph}]
    We use the probabilistic method to show that a graph $H$ with the desired properties exists. We first construct a random multigraph $H'$ on $[N]$ as the union of $\Delta^4/2+\Delta/2$ perfect matchings, $\Delta^3$ for each color in $[\Delta/2]$ and one for each remaining color. We choose the matchings independently and uniformly at random and give each edge copy its matching's color. Thus each node has the required number of incident edges of each color and total degree $\tilde{\Delta}\coloneqq\Delta^4/2+\Delta/2$.

    In the following, we count each pair of parallel edges as a cycle of length $2$ and we call a cycle \emph{short} if its length is at most $2k+3$. Eliminating all short cycles in $H'$ will give the desired simple graph $H$ of girth at least $2k+4$. Before doing this, we first analyze the number of short cycles and we bound the relevant independence numbers in the random multigraph $H'$.
    
    We first prove that for any node $v\in [N]$, the probability that $v$'s induced $(k+1)$-neighborhood in $H'$ contains a cycle is small. We start by exploring the $(k+1)$-neighborhood of $v$ in the breadth-first order. We first reveal the matching partners of nodes at distance at most $k$ to discover the whole neighborhood. We then query the remaining matching incidences at distance $k+1$, keeping the discovered set fixed. Each pair is revealed only once per matching. The neighborhood contains at most $B\coloneqq(1+\tilde\Delta+\tilde\Delta^2+\dots+\tilde\Delta^{k+1})\le 2\tilde\Delta^{k+1}$ nodes. While exploring the $(k+1)$-neighborhood, we reveal the matching edges one by one and for each of them, to check if the edge closes a cycle, we have to check whether it connects to one of the already explored nodes in the $(k+1)$-neighborhood. Each node belongs to exactly $\tilde\Delta$ matchings, and therefore we need to make the check for at most $\tilde\Delta B$ matching edges.
    
    Consider the exploration of a new matching edge of some node $u$ in the $(k+1)$-neighborhood of $v$. Assume that so far we have already seen $t$ nodes in the $(k+1)$-neighborhood of $v$ and we have already determined $m$ edges of the matching to which the new edge belongs. Note the $t$ already revealed nodes include the node $u$ and the $m$ distinct nodes from which those matching edges were queried and thus $t\geq m+1$. The partner of $u$ is chosen uniformly at random among all nodes except $u$ and the $2m$ already matched nodes. The probability that the new edge connects to an already explored node is therefore at most
    \[
    \frac{t-m-1}{N-2m-1} \leq \frac{t}{N} \leq \frac{B}{N}.
    \]
    The first inequality uses $t\le B\le N/2$, which follows from $\tilde\Delta\le\Delta^4$ and $N=2\Delta^{32k}$. A union bound over the at most $\tilde\Delta \cdot B$ matching edges implies that
    \begin{equation}\label{eq:id-graph-ball}
    \Pr[(k+1)\text{-neighborhood of } v \text{ is not a tree}]\le
    \frac{\tilde\Delta\cdot B^2}{N}\le \frac{4\tilde\Delta^{2k+3}}{N}.
    \end{equation}

    We now turn our attention to bounding the independence numbers in $H'$. Fix one of the spanning subgraphs $U$ in the last two conditions of the lemma. It is the union of the $m_U\coloneqq\Delta^3$ matchings of a single color $c\in[\Delta/2]$, or of the $m_U\coloneqq h$ matchings with colors in $\{\Delta/2+(i-1)h+1,\ldots,\Delta/2+ih\}$ for some $1\le i\le k$. Let $\alpha(U)$ be the independence number of $U$. Consider any subset $S\subseteq[N]$ of size $a\le N/2$. For $S$ to be independent in $U$, each node in $S$ must be matched to a node outside $S$ in each of the $m_U$ matchings.

    Fix one of these matchings and reveal the partners of the nodes in $S$ one by one. If the first $j$ nodes have been matched outside $S$, exactly $a-j-1$ of the $N-2j-1$ possible partners of the next node are in $S$. Thus the probability that this node is also matched outside $S$ is
    \[
        1-\frac{a-j-1}{N-2j-1} \le \exp\left(-\frac{a-j-1}{N}\right).
    \]
    Multiplying over $j=0,\ldots,a-1$ and using the independence of the $m_U$ matchings gives
    \[
        \Pr[S\text{ is independent in }U] \le \exp\left(-\frac{m_U \cdot a(a-1)}{2N}\right).
    \]
    Taking a union bound over all $\binom{N}{a}$ subsets of size $a$, we obtain
    \[
        \Pr[\alpha(U)\ge a] \le \binom{N}{a}\cdot \exp\left(-\frac{m_U \cdot a(a-1)}{2N}\right)
        \le \left[\frac{eN}{a}\cdot \exp\left(-\frac{m_U\cdot (a-1)}{2N}\right)\right]^a.
    \]

    Choose $a=\lceil 4N\ln(m_U)/m_U\rceil$. If $a>N/2$, then $\alpha(U)<a$ since even one perfect matching has independence number $N/2$. Otherwise $m_U\ge4$, and the quantity in square brackets above is
    \begin{eqnarray*}
        \frac{eN}{a}\cdot \exp\left(-\frac{m_U\cdot (a-1)}{2N}\right) & \leq &
        \frac{eN}{4N\cdot \ln(m_U)/m_U}\cdot \exp\left(-\frac{m_U\cdot (4N\cdot \ln(m_U)/m_U-1)}{2N}\right)\\
        & = & \frac{e^{1+m_U/(2N)}}{4\cdot m_U\cdot \ln m_U}\ \leq\ \frac{1}{m_U},
    \end{eqnarray*}
    where the last inequality uses $m_U\le N$ and $4\cdot\ln m_U\ge 4\cdot\ln 4>e^{3/2}$. In either case, the probability that $\alpha(U)\ge a$ is at most $m_U^{-a}$. There are $\Delta/2+k\le\Delta$ choices for $U$. Since $m_U\ge2$ and $a\ge N/\Delta^3$, the probability that any of these subgraphs has independence number greater than $4N\cdot\ln(m_U)/m_U$ is at most $\Delta\cdot 2^{-N/\Delta^3}<1/2$.

    By \eqref{eq:id-graph-ball} and linearity of expectation, the number $X$ of nodes whose $(k+1)$-neighborhood is not a tree satisfies $\mathbb{E}[X]\le 4\tilde{\Delta}^{2k+3}$. Markov's inequality gives $X\le 8\tilde{\Delta}^{2k+3}$ with probability at least $1/2$. The independence bounds hold simultaneously with probability greater than $1/2$, so the two events have an intersection of positive probability. We now condition on this intersection.

    Every node on a short cycle sees the whole cycle within distance $k+1$. Thus both endpoints of every edge on a short cycle are counted in $X$, and therefore at most $X\cdot \tilde{\Delta}/2\le s\coloneqq 4\tilde{\Delta}^{2k+4}$ edges lie on short cycles.

    We now modify the matchings to remove the short cycles. Write $L=2k+3$ for the maximum length of a short cycle. Choose an edge $\{u,v\}$ on a short cycle and let $M$ be the perfect matching to which this edge belongs. We choose a second edge $\{x,y\}$ of $M$ that lies on no short cycle and whose endpoints are both at distance greater than $L$ from $\{u,v\}$ in the current graph. To see that such an edge exists, suppose that at most $s$ edges currently lie on short cycles. The two radius-$L$ neighborhoods of $u$ and $v$ together contain at most $4\tilde{\Delta}^L$ nodes. Since each node is incident to one edge of $M$, these neighborhoods exclude at most $4\tilde{\Delta}^L$ edges of $M$. Together with the edges on short cycles, this excludes at most $s+4\tilde{\Delta}^L\le 2s$ edges. The matching has $N/2$ edges, and for $k\ge1$ and $\Delta\ge4$ we have
    \[
        2s\le 8\Delta^{8k+16}\le 2\Delta^{32k-3}=\frac{N}{\Delta^3}<\frac{N}{2}.
    \]

    In $M$, replace $\{u,v\}$ and $\{x,y\}$ by $\{u,x\}$ and $\{v,y\}$. This preserves the perfect matching and hence all the color degrees. We claim that neither new edge lies on a short cycle. A cycle that uses exactly one new edge must contain an old path from $\{u,v\}$ to $\{x,y\}$, and such a path has length greater than $L$. A cycle that uses both new edges either contains such a path as well or contains an old path from $x$ to $y$ that avoids $\{x,y\}$. This latter path has length at least $L$, since otherwise it would have formed a short cycle with $\{x,y\}$. Thus the exchange creates no short cycle. Since it removes the edge $\{u,v\}$, the number of edges on short cycles strictly decreases. After at most $s$ such exchanges, no short cycle remains. In particular, the resulting graph $H$ is simple and has girth at least $2k+4$.

    It remains to check the independence numbers after the exchanges. Consider any of the subgraphs $U$ above. Each exchange deletes at most two edges of $U$. From any set that is independent after the exchange, removing one endpoint of each deleted edge contained in the set gives a set that was independent before the exchange. Hence each exchange increases $\alpha(U)$ by at most two. The total increase is at most $2s\le N/\Delta^3\le 4N\cdot \ln(m_U)/m_U$, where we used $2\le m_U\le\Delta^3$. Adding this to the initial bound of $4N\cdot \ln(m_U)/m_U$ gives the required bound of $8N\cdot \ln(m_U)/m_U$ for each of these subgraphs.
\end{proof}

\end{document}